%% file: main.tex
\documentclass[11pt,a4paper]{article}

\usepackage[utf8]{inputenc}
\usepackage[T1]{fontenc}
\usepackage{amsmath,amssymb,amsthm}
\usepackage{booktabs}
\usepackage{geometry}
\usepackage{authblk}
\usepackage[round,authoryear]{natbib}
\usepackage{hyperref}

\usepackage{graphicx}

\allowdisplaybreaks
\hypersetup{
	colorlinks=true,
	linkcolor=blue,
	citecolor=blue,
	urlcolor=blue
}

\newtheorem{theorem}{Theorem}
\newtheorem{proposition}{Proposition}
\newtheorem{lemma}{Lemma}
\newtheorem{corollary}{Corollary}
\theoremstyle{definition}
\newtheorem{assumption}{Assumption}

\newcommand{\R}{\mathbb{R}}
\newcommand{\E}{\mathbb{E}}

\title{Separating abrupt and gradual latent trends from environmental
	effects in Poisson models for daily health counts}

\author[1,2]{Attila Lovas}
\author[3]{Marcell Tukora}
\author[4]{Brigitta Szil\'agyi}
\author[5]{P\'eter S\'otonyi}

\affil[1]{HUN-REN Alfr\'ed R\'enyi Institute of Mathematics, Budapest, Hungary}
\affil[2]{Department of Analysis and Operations Research, Institute of Mathematics,
	Budapest University of Technology and Economics, Budapest, Hungary}
\affil[3]{HUN-REN Wigner Research Centre for Physics, Budapest, Hungary}
\affil[4]{Department of Geometry, Institute of Mathematics,
	Budapest University of Technology and Economics, Budapest, Hungary}
\affil[5]{Department of Vascular and Endovascular Surgery, Heart and Vascular Centre,
	Semmelweis University, Budapest, Hungary}

\date{}

\begin{document}
	
	\maketitle
	
	\begin{abstract}
		Time-series studies of weather, air pollution and health model daily counts by Poisson regression
		with a smooth function of time for non-environmental variation. In routinely collected health-care
		data this variation is not smooth: changes of registration practice, catchment or triage, and the
		COVID-19 pandemic shift the level of the series abruptly. A latent-trend Poisson model is proposed
		in which the log latent trend is the sum of a smooth component with a squared second-difference
		penalty and a piecewise-constant component with an $\ell_1$ penalty on its increments; exposures
		enter through penalised distributed-lag non-linear terms. The criterion is jointly convex. Existence,
		uniqueness of the fitted intensity and a rank condition for the identifiability of trend, level shifts
		and exposure effects are proved, the bias caused by unmodelled level shifts is derived, asymptotic
		normality and variance consistency are established under $\beta$-mixing exposures alongside exact
		post-selection validity via Poisson data thinning, and an exact active-set algorithm with cost linear
		in the series length is given. In simulations the method reduces the error of the exposure--response
		curve by one quarter to one half relative to spline-of-time and time-stratified models, cuts
		exposure error by 41\% and latent-trend error more than threefold relative to a smooth-only
		trend when sharp breaks coincide with seasonal temperature ramps, and improves on an earlier
		EM-type product model; Poisson data thinning restores nominal cold-tail coverage under
		post-selection uncertainty. An application to emergency-department registrations in Budapest
		identifies registration breaks and the pandemic drop while estimating temperature effects.
	\end{abstract}
	
	\noindent\textbf{Keywords:}
	change points; distributed lag non-linear model; emergency department;
	fused lasso; Poisson regression; trend filtering
	
	\medskip
	
	\noindent\textbf{Corresponding author:} Attila Lovas\\
	HUN-REN Alfr\'ed R\'enyi Institute of Mathematics,
	Re\'altanoda utca 13--15, H-1053 Budapest, Hungary\\
	\href{mailto:lovas.attila@renyi.hu}{lovas.attila@renyi.hu}
	
	\input{intro}
	\input{model}
	\input{theory}
	\input{simulation}

	\input{application}
	\input{discussion}

	\section*{Funding}
	This research was supported by the J\'anos Bolyai Research Scholarship of the Hungarian Academy of Sciences,
	by the National Research, Development and Innovation Office (NKFIH) through OTKA grant K~143529, by the
	Thematic Excellence Program 2021 (National Research, Development and Innovation Office, subprogram
	``Artificial intelligence, large networks, data security: mathematical foundation and applications''),
	and by the Higher Education Excellence Program of the Ministry of Human Capacities in the frame of the
	Biotechnology research area of Budapest University of Technology and Economics (BME FIKP-BIO).
	
	\section*{Acknowledgements}
	On behalf of the project, we acknowledge the use of the Komondor supercomputer operated by the Governmental
	Information-Technology Development Agency (DKF), Hungary. The authors also thank M\'aty\'as Constans for his
	contribution to the preliminary IWSM 2019 study on which the motivating product model builds.
	
	\section*{Declaration of generative AI and AI-assisted technologies in the writing process}
	During the preparation of this work, the authors used automated generative AI tools to assist with software
	prototyping, code verification, and language editing. After using these tools, the authors reviewed, verified,
	and edited all mathematical arguments, computational experiments, and manuscript text as needed, and take
	full responsibility for the content of the publication.
	
	\section*{Ethics approval}
	This retrospective methodological study analysed exclusively de-identified, daily aggregated emergency-department
	registration counts with no individual-level patient identifiers. Institutional and national ethics approval
	details are to be inserted prior to journal submission [TUKEB / Semmelweis University RKEB approval number to be
	inserted by P.~S\'otonyi].
	
	\section*{Software and data availability}
	The Python package \texttt{ltpoisson}, the simulation code and the scripts that reproduce all tables
	and figures are available at \url{https://github.com/tukorama/latent-trend-poisson}. The individual-level ED
	records cannot be shared; aggregated daily series are available from the authors upon reasonable request
	and subject to the data owner's approval.
	
	\bibliographystyle{plainnat}
	\bibliography{refs}
	
	\appendix
	\input{appendix}

\end{document}

%% file: intro.tex
\section{Introduction}\label{sec:intro}

Daily counts of hospital admissions, emergency-department (ED) visits or deaths are the
standard outcome of time-series studies on the health effects of weather and air pollution
\citep{Bhaskaran13}. The usual model is a (quasi-)Poisson regression in which the exposure
enters through a distributed-lag, possibly non-linear term \citep{Armstrong06,Gasparrini10,Gasparrini17}
and the slowly varying part of the series --- demographic change, secular trends, seasonality not
explained by the exposure --- is absorbed by a smooth function of calendar time, typically a
regression spline with 4--8 degrees of freedom per year \citep{Dominici02,Peng06}, or by fixed
effects of time strata as in the time-stratified case-crossover design and its conditional
Poisson equivalent \citep{Armstrong14}. A related non-parametric proposal, motivated by fatal
pulmonary embolism and weather in Budapest \citep{Toro16}, is the Cox-process model of
\citet{Lovas19}, which writes the intensity as the product of a latent trend and a link function
of the environment and estimates both by an EM-type alternation.

All of these approaches assume that the part of the series that is not caused by the exposure
varies \emph{smoothly}. Routinely collected health-care data violate this assumption in a
characteristic way. Registration practices and coding rules change from one day to the next,
hospitals take over or hand over parts of a catchment area, triage pathways are reorganised,
and exceptional events --- most prominently the COVID-19 pandemic --- shift the level of
utilisation abruptly. The ED series analysed in this paper (Section~\ref{sec:app}) shows a
drop of about one third in March 2020 and a temporary drop of similar size in the first quarter of 2018;
before January 2015, when registration became complete, the series ran at a small fraction of its later
level, and those years had to be excluded. A smooth trend either spreads such a step over
several weeks, leaving a residual that is partly attributed to exposures that happen to change in the same
weeks (in spring, temperature rises steeply), or it must be made so flexible that it also follows the
short-term variation that carries the information about the exposure. Fixed time strata avoid the
first problem only if the strata boundaries happen to coincide with the breaks.

This paper proposes a \emph{latent-trend Poisson model} in which the log of the latent trend is the sum
of a smooth component with a curvature penalty and a piecewise-constant component with an $\ell_1$
(fused-lasso) penalty on its increments, combined with penalised distributed-lag non-linear exposure terms
and unpenalised calendar effects. The contributions are as follows.
\begin{enumerate}
\item \textbf{Model.} The smooth-plus-jump trend separates gradual from abrupt non-environmental variation
within one convex penalised likelihood (Section~\ref{sec:model}). Jumps are estimated, not specified: the
locations of structural changes need not be known.
\item \textbf{Theory.} Existence of the estimator, uniqueness of the fitted intensity, and a simple rank
condition under which the smooth trend, the level shifts and the exposure effects are separately identified
are established (Theorem~\ref{thm:unique}). An explicit expression for the bias of exposure effects caused by an
unmodelled level shift (Proposition~\ref{prop:leakage}) shows why smooth trends are not sufficient; asymptotic
normality and variance consistency are proved under $\beta$-mixing exposures (Theorem~\ref{thm:asymp}), and
post-selection validity is established via Poisson data thinning (Corollary~\ref{cor:thinning}).
\item \textbf{Computation.} An exact active-set algorithm with banded Newton sub-problems has cost linear in the
length of the series and terminates finitely at a certified global optimum (Theorem~\ref{thm:algorithm}).
Tuning parameters have a scale-free interpretation and are chosen by blocked cross-validation.
\item \textbf{Evidence.} A simulation study compares the method with the standard spline-of-time DLNM, the
time-stratified model and the original algorithm of \citet{Lovas19}; an application to ED registrations in
Budapest illustrates the method. An open-source Python implementation (\texttt{ltpoisson}) reproduces all
results.
\end{enumerate}

The two ingredients of the trend are well known in isolation: quadratic difference penalties go back to
\citet{Whittaker23} and are the basis of P-splines \citep{EilersMarx96}, and $\ell_1$ penalties on differences
underlie the fused lasso \citep{Tibshirani05}, total-variation change-point estimation \citep{Harchaoui10} and
trend filtering \citep{Kim09,Tibshirani14}. Change points in regression models are classically handled by
dynamic programming over segmentations \citep{BaiPerron98,Killick12}, and latent processes for count series by
state-space or parameter-driven models \citep{Zeger88}. To the best of the authors' knowledge, an additive
smooth-plus-sparse-jump baseline has not been combined with penalised distributed-lag exposure terms in a
single convex Poisson criterion for environmental epidemiology, nor has the consequence of unmodelled level
shifts for exposure--response estimates been quantified as in Proposition~\ref{prop:leakage}.

The rest of the paper is organised as follows. Section~\ref{sec:model} introduces the model, Section~\ref{sec:theory}
its properties, the algorithm, inference and the choice of tuning parameters. Section~\ref{sec:sim} reports the simulation
study and Section~\ref{sec:app} the application. Section~\ref{sec:disc} discusses limitations and extensions.
Proofs are in the Appendix.

%% file: model.tex
\section{The latent-trend Poisson model}\label{sec:model}

\subsection{From the product model to a smooth-plus-jump log-linear model}

Let $N_t$ denote the number of registered events (for example, emergency-department
registrations with a given diagnosis) on day $t=1,\ldots,T$ and let
$\boldsymbol{x}_t\in\R^{p_0}$ collect the environmental variables observed on that day.
\citet{Lovas19} assumed that, conditionally on the environment, $N_t$ is Poisson with
intensity $\lambda(t,\boldsymbol{x}_t)=f(t)^2 g(\boldsymbol{x}_t)$, where $g$ describes the
reaction of the population to its environment and $f^2$ is a slowly varying latent trend
that absorbs demographic change, habits and changes of health-care organisation.
The present paper keeps the multiplicative separation of the two sources of variation but
changes three ingredients that limit the original formulation in practice.

\begin{enumerate}
\item \emph{Abrupt changes.} Changes of registration practice, of triage rules or of the
catchment population, and events such as the COVID-19 pandemic, shift the level of the
series within days. A roughness penalty on $f$ either smooths such a step over several
weeks (and the residual step is then partly attributed to whatever exposure happens to change
at the same time of the year) or must be so weak that the trend also follows short-term,
weather-driven fluctuations. The latent trend is therefore decomposed into a smooth
component and a sparse sequence of level shifts.
\item \emph{Delayed and calendar effects.} The intensity on day $t$ depends on the exposure
history $\boldsymbol{x}_{t},\boldsymbol{x}_{t-1},\ldots,\boldsymbol{x}_{t-L}$ (cold effects on
cardiovascular events, for instance, are known to persist for one to three weeks;
\citealp{Armstrong06,Gasparrini10}) and on the day of the week and public holidays, which
modulate ED registrations by more than 30\%. The environmental factor is written as a
penalised distributed-lag non-linear model \citep[DLNM;][]{Gasparrini10,Gasparrini17} and
calendar effects enter as unpenalised covariates.
\item \emph{Convexity.} The model is formulated on the log scale with penalties that are
convex in all unknowns jointly. Estimation then reduces to a single convex programme with a
certificate of optimality, instead of an alternating scheme whose fixed points are hard to
characterise.
\end{enumerate}

\subsection{Model}

Conditionally on the exposure process, $N_1,\ldots,N_T$ are independent with
\begin{equation}\label{eq:model}
N_t \sim \text{Poisson}(\lambda_t),\qquad
\log \lambda_t = \underbrace{a_t + b_t}_{\log q_t} + \boldsymbol{z}_t^\top\boldsymbol{\theta} + o_t ,
\end{equation}
where $o_t$ is a known offset (for example the logarithm of the population at risk),
\begin{itemize}
\item $\boldsymbol{a}=(a_1,\ldots,a_T)^\top$ is the \emph{smooth trend},
\item $\boldsymbol{b}=(b_1,\ldots,b_T)^\top$ with $b_1=0$ is the \emph{level-shift} (jump)
component: $b_t=\sum_{j<t}\delta_j$ with jump sizes $\boldsymbol{\delta}\in\R^{T-1}$,
$\delta_j$ being the change of level between days $j$ and $j+1$,
\item $\boldsymbol{z}_t^\top\boldsymbol{\theta}=\sum_{k}\boldsymbol{z}_{kt}^\top\boldsymbol{\theta}_k$
collects the design terms: calendar indicators and, for each exposure, a cross-basis.
\end{itemize}
The latent trend $q_t=\exp(a_t+b_t)$ is the expected count on day $t$ at the reference
values of all exposures and on a reference calendar day; it plays the role of $f(t)^2 g(\bar{\boldsymbol x})$
in \citet{Lovas19}. Relative risks $\exp(\boldsymbol z^\top\boldsymbol\theta)$ are
interpreted, as usual, conditionally on the trend.

\paragraph{Cross-basis.} For a scalar exposure $x$ with maximal lag $L$, the
exposure--lag--response surface is
\[
f(x,\ell)=\sum_{i=1}^{m_x}\sum_{k=1}^{m_\ell}\theta_{ik}\,\{B_i(x)-B_i(x_{\text{ref}})\}\,C_k(\ell),
\qquad \ell=0,\ldots,L,
\]
where $B_1,\ldots,B_{m_x}$ is a cubic B-spline basis with equidistant knots
\citep{EilersMarx96}, $x_{\text{ref}}$ is a reference value (so that $f(x_{\text{ref}},\ell)=0$),
and $C_1,\ldots,C_{m_\ell}$ is a lag basis. In the simulations and in the application the lag
basis consists of $m_\ell=6$ cubic B-splines in $\log(1+\ell)$, which gives more flexibility at
short lags; the identity basis ($m_\ell=L+1$, i.e.\ a lag structure regularised only by penalties)
is available as an option. The corresponding block of the design matrix has entries
$z_{t,(ik)}=\sum_{\ell=0}^{L}\{B_i(x_{t-\ell})-B_i(x_{\text{ref}})\}C_k(\ell)$. The penalty is
\[
\boldsymbol\theta^\top\big[\boldsymbol P_x\otimes\boldsymbol I + \boldsymbol I\otimes \boldsymbol P_\ell\big]\boldsymbol\theta ,
\]
with second-order difference penalties $\boldsymbol P_x=\boldsymbol D_2^\top\boldsymbol D_2$ and
$\boldsymbol P_\ell$ in the exposure and in the lag direction \citep[cf.][]{Gasparrini17}; with the
identity lag basis a ridge $\boldsymbol I\otimes\operatorname{diag}\{(\ell/L)^2\}_{\ell=0}^{L}$ that
grows with the lag and shrinks distant lags towards zero can be added. The cumulative (overall) relative risk of a sustained
exposure $x$ is $\text{RR}(x)=\exp\{\sum_{\ell}f(x,\ell)\}$. Linear distributed-lag terms
(for pollutants) and categorical exposures with lags (for weather-front types) are special
cases with $m_x=1$ and with indicator ``bases'', respectively. All penalised terms are
collected in a block-diagonal positive semi-definite matrix $\boldsymbol S$; unpenalised calendar
covariates have zero blocks.

\subsection{Penalised likelihood}

Let $w_t\in\{0,1\}$ be observation weights ($w_t=0$ for days with missing data or for days
held out in cross-validation) and let $\boldsymbol\eta=\boldsymbol a+\boldsymbol b+\boldsymbol Z\boldsymbol\theta+\boldsymbol o$.
The estimator minimises
\begin{equation}\label{eq:objective}
F(\boldsymbol a,\boldsymbol\delta,\boldsymbol\theta)=
\underbrace{\sum_{t=1}^{T} w_t\{e^{\eta_t}-N_t\eta_t\}}_{\ell(\boldsymbol\eta)}
+\frac{\beta_s}{2}\,\|\boldsymbol D_2\boldsymbol a\|_2^2
+\beta_j\,\|\boldsymbol\delta\|_1
+\frac12\,\boldsymbol\theta^\top\boldsymbol S\boldsymbol\theta ,
\end{equation}
where $\boldsymbol D_2$ is the $(T-2)\times T$ second-difference matrix. The quadratic term is the
Whittaker--Henderson graduation penalty \citep{Whittaker23}: it leaves linear trends unpenalised
and, for Poisson counts with mean $\bar\mu$, $\beta_s=\bar\mu h^4$ corresponds to an
equivalent smoothing kernel of a width of roughly $h$ days. The $\ell_1$ term is a fused-lasso
penalty on $\boldsymbol b$ \citep{Tibshirani05}, so that only a few level shifts are non-zero.
The two trend components play different roles: curvature in $\boldsymbol a$ is cheap when it is spread
over many days but expensive when it is concentrated, whereas a jump in $\boldsymbol b$ costs
$\beta_j|\delta_j|$ irrespective of how abruptly it occurs. A transition is therefore attributed
to $\boldsymbol b$ when it is shorter than the smoothing scale of $\boldsymbol a$ and large compared with the noise of
cumulative residual sums, whose standard deviation is about $\sqrt{\bar\mu T}$; this motivates the
scale-free parametrisation
\begin{equation}\label{eq:scalefree}
\beta_s=\bar\mu\,h^4,\qquad \beta_j=c\,\sqrt{\bar\mu\,T},
\end{equation}
with tuning parameters $h$ (days) and $c$ (dimensionless). The overall amount of exposure
smoothing is controlled by a multiplier $\kappa$ of $\boldsymbol S$.

The original model of \citet{Lovas19} corresponds, informally, to $\beta_j=\infty$, to a
first-difference penalty on $f$ instead of $\log q$, to a kernel estimate of $g$ on the
contemporaneous exposure, and to no calendar terms.

%% file: theory.tex
\section{Theoretical properties}\label{sec:theory}

Throughout, $\boldsymbol C$ denotes the $T\times(T-1)$ matrix with $(\boldsymbol C\boldsymbol\delta)_t=\sum_{j<t}\delta_j$,
so that $\boldsymbol b=\boldsymbol C\boldsymbol\delta$ and $\boldsymbol D_1\boldsymbol C=\boldsymbol I_{T-1}$ for the first-difference
matrix $\boldsymbol D_1$; $\boldsymbol\tau=(1,\ldots,T)^\top$; $\mathcal{T}_+=\{t:w_t>0\}$; and
$\boldsymbol V_0$ is a matrix whose columns span the null space of $\boldsymbol S$ (in the applications,
the unpenalised calendar covariates). Proofs are given in Appendix~\ref{app:proofs}.

\subsection{Existence and uniqueness}

\begin{assumption}[no degenerate direction]\label{ass:A1}
There is no non-zero pair $(\boldsymbol a,\boldsymbol\theta)$ with $\boldsymbol D_2\boldsymbol a=\boldsymbol 0$ and $\boldsymbol S\boldsymbol\theta=\boldsymbol 0$
such that $\boldsymbol u=\boldsymbol a+\boldsymbol Z\boldsymbol\theta$ satisfies $u_t\le 0$ for all $t\in\mathcal T_+$
and $u_t=0$ for all $t\in\mathcal T_+$ with $N_t>0$.
\end{assumption}

Assumption~\ref{ass:A1} excludes, for instance, an unpenalised indicator that is non-zero
only on days with zero counts (its coefficient would diverge to $-\infty$). It holds as soon as
the unpenalised directions $\{\alpha\boldsymbol 1+\beta\boldsymbol\tau+\boldsymbol Z\boldsymbol V_0\boldsymbol\gamma\}$
restricted to days with positive counts have full column rank.

\begin{proposition}[existence; uniqueness of the fitted intensity]\label{prop:existence}
$F$ is convex. Under Assumption~\ref{ass:A1} its set of minimisers $\mathcal M$ is non-empty,
convex and compact, and the fitted linear predictor $\hat\eta_t$ is the same for every
minimiser and every $t\in\mathcal T_+$.
\end{proposition}

Uniqueness of the components requires that the unpenalised calendar directions cannot be
re-expressed as a combination of a linear trend and level shifts placed at days where the
solution has no jump:

\begin{theorem}[identifiability of trend, jumps and exposure effects]\label{thm:unique}
Let $w_t>0$ for all $t$, let Assumption~\ref{ass:A1} hold, let $\hat{\boldsymbol x}=(\hat{\boldsymbol a},\hat{\boldsymbol\delta},\hat{\boldsymbol\theta})$
be a point in the relative interior of $\mathcal M$ and $\hat A=\{j:\hat\delta_j\neq 0\}$.
If the $(T-1-|\hat A|)\times(1+\operatorname{rank}\boldsymbol V_0)$ matrix
\begin{equation}\label{eq:rank}
\big[\,\boldsymbol 1_{T-1},\ \boldsymbol D_1\boldsymbol Z\boldsymbol V_0\,\big]_{j\notin\hat A}
\end{equation}
has full column rank, then $\mathcal M=\{\hat{\boldsymbol x}\}$: the smooth trend, the level shifts and the
exposure and calendar coefficients are uniquely determined.
\end{theorem}

The condition is mild: the first differences of day-of-week and holiday indicators are not
constant over the $T-1-|\hat A|$ jump-free positions, so \eqref{eq:rank} has full rank whenever
$T$ exceeds a few weeks. The software checks it numerically after every fit. (Directions with $\boldsymbol Z\boldsymbol V_0\boldsymbol\gamma\equiv\boldsymbol 0$, such as the partition-of-unity redundancy of a centred B-spline basis, change neither the intensity nor any effect curve; they are removed by a negligible ridge and excluded from the check.)
Theorem~\ref{thm:unique} formalises the separation of the latent trend from the environmental
effect asked for by \citet{Lovas19}: the separation is not a matter of initialisation of an
iterative scheme but a property of the convex criterion.

\subsection{Computation}

For a fixed jump support $A$ and sign vector $\boldsymbol\sigma\in\{-1,1\}^{|A|}$, replacing
$\beta_j\|\boldsymbol\delta\|_1$ by $\beta_j\boldsymbol\sigma^\top\boldsymbol\delta_A$ gives a smooth, strictly convex
sub-problem in $(\boldsymbol a,\boldsymbol\delta_A,\boldsymbol\theta)$. Its Newton system has the block form
\[
\begin{pmatrix}\boldsymbol W+\beta_s\boldsymbol D_2^\top\boldsymbol D_2 & \boldsymbol W\boldsymbol Z_A\\
\boldsymbol Z_A^\top\boldsymbol W & \boldsymbol Z_A^\top\boldsymbol W\boldsymbol Z_A+\boldsymbol S_A\end{pmatrix},
\qquad \boldsymbol Z_A=[\boldsymbol C_A,\boldsymbol Z],\ \ \boldsymbol S_A=\operatorname{diag}(\boldsymbol 0,\boldsymbol S),
\]
with $\boldsymbol W=\operatorname{diag}(w_t\mu_t)$. The upper-left block is pentadiagonal and positive
definite, so the system is solved by one banded Cholesky factorisation and a Schur complement of
dimension $|A|+p$.

\begin{theorem}[algorithm]\label{thm:algorithm}
(i) For fixed $(A,\boldsymbol\sigma)$, if $w_t>0$ for all $t$ and the rank condition \eqref{eq:rank} holds
with $\hat A$ replaced by $A$, damped Newton iterations with backtracking line search converge
globally and locally quadratically to the unique minimiser of the sub-problem; each iteration
costs $O\{T(|A|+p)^2+(|A|+p)^3\}$ operations, i.e.\ it is linear in the length of the series.
(ii) The active-set (feature-sign) algorithm of Box~1 terminates after finitely many outer
iterations at a point satisfying the Karush--Kuhn--Tucker conditions of \eqref{eq:objective},
and hence at a global minimiser of $F$.
\end{theorem}

\begin{center}
\fbox{\begin{minipage}{0.93\textwidth}\small
\textbf{Box 1. Active-set algorithm for \eqref{eq:objective}.}\\[2pt]
Start with $A=\emptyset$; solve the smooth problem. Repeat:
\begin{enumerate}\setlength{\itemsep}{0pt}
\item Compute the jump gradients $g_j=\sum_{t>j}w_t(\hat\mu_t-N_t)$, $j\notin A$
  (one cumulative sum). If $\max_{j\notin A}|g_j|\le\beta_j$, stop: the KKT conditions hold.
\item Add $j^\star=\arg\max_{j\notin A}|g_j|$ to $A$ with sign $\sigma_{j^\star}=-\operatorname{sign}(g_{j^\star})$.
\item Solve the sign-restricted sub-problem by Newton's method. If a coefficient changes sign,
  perform a discrete line search over the points where coefficients cross zero, keep the point
  with the smallest value of $F$, remove the zeroed coefficients from $A$ and repeat step 3.
\end{enumerate}
Finally (relaxed estimator) refit the jump sizes on $\hat A$ without shrinkage, discarding jumps
smaller than $0.01$ on the log scale.
\end{minipage}}
\end{center}

An alternating-direction method of multipliers \citep{Boyd11} applied to the splitting
$\boldsymbol s=\boldsymbol D_1\boldsymbol b$ converges to the same solution \citep{Eckstein92} and is included in
the software for verification; on a simulated series of seven years it reached the same objective
value (to ten significant digits) as the active-set method but was about 60 times slower.

\subsection{Inference and the separation of time scales}\label{sec:asymptotics}

Conditionally on the selected jump support $\hat A$ and on the tuning parameters, the relaxed
estimator is a penalised likelihood estimator with the smooth penalty
$\frac{\beta_s}{2}\|\boldsymbol D_2\boldsymbol a\|^2+\frac12\boldsymbol\theta^\top\boldsymbol S\boldsymbol\theta$. Following the
Bayesian interpretation of quadratic penalties \citep{Nychka88,MarraWood12,Wood17}, the
covariance of $\hat{\boldsymbol\theta}$ is approximated by
$\hat\phi\,\boldsymbol M^{-1}$, where $\boldsymbol M$ is the Schur complement above evaluated at the optimum
(the $\boldsymbol\theta$-block of the inverse penalised Hessian) and
$\hat\phi=\sum_t w_t(N_t-\hat\mu_t)^2/\hat\mu_t\,/\,(n-\text{edf})$ is a Pearson estimate of the
dispersion with effective degrees of freedom $\text{edf}=\operatorname{tr}(\boldsymbol H^{-1}\boldsymbol F)$.
Pointwise intervals for any linear functional --- a cumulative relative risk, a lag-specific
effect, or $\log q_t$ --- follow by the delta method.

The following proposition explains why the smooth-plus-jump trend improves the exposure estimates.
Write $\boldsymbol P_a$ for the (working, IRLS-weighted) smoother matrix of the trend given the jump
support, $\boldsymbol P_a=(\boldsymbol W+\beta_s\boldsymbol D_2^\top\boldsymbol D_2)^{-1}\boldsymbol W$, and
$\tilde{\boldsymbol Z}=(\boldsymbol I-\boldsymbol P_a)\boldsymbol Z$ for the high-frequency part of the design.

\begin{proposition}[trend leakage]\label{prop:leakage}
Let the true log-intensity be $\boldsymbol a_0+\boldsymbol b_0+\boldsymbol Z\boldsymbol\theta_0$ and consider one
Fisher-scoring (penalised IRLS) step started at the truth, with jump support $A$ fixed and the
jump sizes unpenalised. Put $\boldsymbol Q=\boldsymbol W(\boldsymbol I-\boldsymbol P_a)$ and
$\boldsymbol R_A=\boldsymbol Q-\boldsymbol Q\boldsymbol C_A(\boldsymbol C_A^\top\boldsymbol Q\boldsymbol C_A)^{-1}\boldsymbol C_A^\top\boldsymbol Q$. Then the
deterministic part of the error of $\hat{\boldsymbol\theta}$ is
\begin{equation}\label{eq:leak}
\hat{\boldsymbol\theta}-\boldsymbol\theta_0 = (\boldsymbol Z^\top\boldsymbol R_A\boldsymbol Z+\boldsymbol S)^{-1}
\big\{\boldsymbol Z^\top\boldsymbol R_A\,\boldsymbol a_0+\boldsymbol Z^\top\boldsymbol R_A\,\boldsymbol b_0-\boldsymbol S\boldsymbol\theta_0\big\}.
\end{equation}
If $A$ contains the true jump locations, $\boldsymbol R_A\boldsymbol b_0=\boldsymbol 0$, and only the smoothing bias of the
smooth component and the penalty bias remain. If $A=\emptyset$, $\boldsymbol Z^\top\boldsymbol R_A\boldsymbol b_0=\tilde{\boldsymbol Z}^\top\boldsymbol W\boldsymbol b_0
=\boldsymbol Z^\top\boldsymbol W(\boldsymbol I-\boldsymbol P_a)\boldsymbol b_0$: an unmodelled jump of size $J$ leaves the residual profile
$(\boldsymbol I-\boldsymbol P_a)\boldsymbol b_0$, which is antisymmetric around the break with amplitude $\approx J/2$ and width
$\approx h$ days, and the bias is proportional to the weighted inner product of this profile with the
exposure design around the break.
\end{proposition}

Proposition~\ref{prop:leakage} makes precise when a smooth trend is not enough: the bias is
large when the exposure changes systematically around the time of a structural change (for
instance, a drop of registrations in early spring, when temperature rises), and it cannot be
removed by decreasing $h$ without also letting the trend absorb exposure-driven variation
(which inflates the variance because the high-frequency design $\tilde{\boldsymbol Z}$ shrinks).

\begin{assumption}[regularity and $\beta$-mixing]\label{ass:A2}
Consider a sequence of models with $T\to\infty$, $w_t=1$ for all $t$, true log-intensity
$\eta_{0,t}=a_{0,t}+b_{0,t}+\boldsymbol z_t^\top\boldsymbol\theta_0+o_t$, and conditionally independent
counts $N_t\mid\boldsymbol Z$ with $\E(N_t\mid\boldsymbol Z)=\mu_{0,t}=\exp(\eta_{0,t})$ and
$\operatorname{Var}(N_t\mid\boldsymbol Z)=\phi\,\mu_{0,t}$ (with $\phi\ge 1$ and $\sup_t\E(|N_t-\mu_{0,t}|^{2+\nu}\mid\boldsymbol Z)\le C_\nu<\infty$ for some $\nu>0$).
Assume:
\begin{enumerate}\setlength{\itemsep}{0pt}
\item[(i)] $a_{0,t}=\alpha(t/T)$ for a fixed $\alpha\in C^2[0,1]$, and $b_{0,t}=\sum_{k=1}^{K_0}\delta_{0,k}\mathbf 1\{t>j_k^*\}$
  has a fixed number $K_0<\infty$ of jumps at $j_k^*=\lfloor\rho_k T\rfloor$ with $0<\rho_1<\cdots<\rho_{K_0}<1$.
\item[(ii)] The design rows $\{\boldsymbol z_t\}_{t=1}^T\subset\R^p$ (fixed dimension $p$) are strictly stationary
  and $\beta$-mixing with $\sup_t\|\boldsymbol z_t\|_2\le M_Z<\infty$ and $\sum_{m\ge 1}\beta(m)^{\delta/(2+\delta)}<\infty$
  for some $\delta>0$; offsets are uniformly bounded so that $0<w_{\min}\le\mu_{0,t}\le w_{\max}<\infty$ for all $t$.
\item[(iii)] The tilted stationary covariance $\boldsymbol I_\theta:=\bar q_0\,\operatorname{Cov}_{\tilde\pi}(\boldsymbol z_1)$,
  where $\bar q_0:=\int_0^1\exp\{\alpha(u)+\sum_{k=1}^{K_0}\delta_{0,k}\mathbf 1(u>\rho_k)\}\,du$ and
  $d\tilde\pi(\boldsymbol z)\propto e^{\boldsymbol z^\top\boldsymbol\theta_0}\,d\pi(\boldsymbol z)$, is positive definite.
\end{enumerate}
\end{assumption}

Let $\boldsymbol H_a:=\boldsymbol W^{1/2}(\boldsymbol W+\beta_s\boldsymbol D_2^\top\boldsymbol D_2)^{-1}\boldsymbol W^{1/2}$
denote the symmetrised Whittaker smoother matrix evaluated at $\boldsymbol W=\operatorname{diag}(\mu_{0,t})$, so that
$\boldsymbol Q=\boldsymbol W^{1/2}(\boldsymbol I-\boldsymbol H_a)\boldsymbol W^{1/2}$.

\begin{lemma}[smoother bias and effective degrees of freedom]\label{lem:smoother}
Under Assumption~\ref{ass:A2} with $\beta_s=\bar\mu\,h_T^4$ ($h_T\to\infty$):
\begin{enumerate}\setlength{\itemsep}{0pt}
\item[(i)] $\|\boldsymbol Q^{1/2}\boldsymbol a_0\|_2^2 \le \beta_s\|\boldsymbol D_2\boldsymbol a_0\|_2^2
  \le \bar\mu\,\|\alpha''\|_\infty^2\,h_T^4 T^{-3}$.
\item[(ii)] Let $\boldsymbol G_{\mathrm{det}}:=(w_{\min}\boldsymbol I+\beta_s\boldsymbol D_2^\top\boldsymbol D_2)^{-1}$.
  Then $\boldsymbol W^{1/2}\boldsymbol H_a\boldsymbol W^{1/2}\preceq\boldsymbol W\boldsymbol G_{\mathrm{det}}\boldsymbol W$
  and there is a constant $C_0>0$ depending only on $(w_{\min},w_{\max},\bar\mu)$ such that
  $\operatorname{tr}(\boldsymbol H_a)\le 3+C_0 T/h_T$ and
  $\operatorname{tr}(\boldsymbol G_{\mathrm{det}})\le w_{\min}^{-1}(3+C_0 T/h_T)$.
\end{enumerate}
\end{lemma}

\begin{theorem}[asymptotic normality under $\beta$-mixing exposures]\label{thm:asymp}
Let Assumption~\ref{ass:A2} hold, let $h_T\to\infty$ with $h_T=o(T^{3/4})$, and let the exposure penalty satisfy
$\kappa_T=o(T^{1/2})$. Suppose the support $A$ used in the relaxed fit satisfies $|A|=K_0$ and
$\max_{1\le k\le K_0}|j_k-j_k^*|\le\Delta_T=o(\min(h_T,T^{1/2}))$ (with probability tending to one).
Then the relaxed estimator $\hat{\boldsymbol\theta}$ satisfies
\[
\sqrt T(\hat{\boldsymbol\theta}-\boldsymbol\theta_0)\xrightarrow{d} N(\boldsymbol 0,\phi\,\boldsymbol I_\theta^{-1})
\qquad\text{and}\qquad
T\hat\phi\,\boldsymbol M^{-1}\xrightarrow{p}\phi\,\boldsymbol I_\theta^{-1}.
\]
\end{theorem}

Theorem~\ref{thm:asymp} establishes exact $\sqrt T$-consistency and asymptotic normality for any jump support
$A$ localised within $o(\min(h_T,T^{1/2}))$ days of $A_0$ (for example, $O_p(\log T)$ localisation as in
\citealp{Harchaoui10}), without requiring independence across days for the exposures or deterministic weights.
When $A=\hat A$ is selected from the same counts $\boldsymbol N$ used for inference, finite-sample selection
dependence can cause modest under-coverage (Section~\ref{sec:sim}). Under the Poisson model, exact
post-selection validity is obtained without discarding days by \emph{Poisson data thinning}
\citep{RasinesYoung23,Neufeld24}:

\begin{corollary}[post-selection validity via Poisson data thinning]\label{cor:thinning}
Suppose $N_t\mid\boldsymbol Z\sim\operatorname{Poisson}(\mu_{0,t})$ independently ($\phi=1$) and fix
$\gamma\in(0,1)$. Draw $N_t^{(1)}\mid N_t\sim\operatorname{Binomial}(N_t,\gamma)$ independently across $t$ and
set $N_t^{(2)}=N_t-N_t^{(1)}$. Let $(\hat h,\hat c,\hat\kappa,\hat A)$ be selected from $\boldsymbol N^{(1)}$
alone (with offset $o_t+\log\gamma$), and let $\hat{\boldsymbol\theta}^{(2)}$ and $\boldsymbol M^{(2)}$ be the
relaxed estimator and Schur complement fitted on $\boldsymbol N^{(2)}$ with fixed support $\hat A$ and offset
$o_t+\log(1-\gamma)$. Then $\boldsymbol N^{(1)}\perp\!\!\!\perp\boldsymbol N^{(2)}\mid\boldsymbol Z$, and on any
sequence where $\hat A$ satisfies the localisation condition of Theorem~\ref{thm:asymp} with probability tending
to one,
\[
\sqrt T\big(\hat{\boldsymbol\theta}^{(2)}-\boldsymbol\theta_0\big)
\xrightarrow{d} N\big(\boldsymbol 0,\,(1-\gamma)^{-1}\boldsymbol I_\theta^{-1}\big)
\qquad\text{and}\qquad
T\big(\boldsymbol M^{(2)}\big)^{-1}\xrightarrow{p}(1-\gamma)^{-1}\boldsymbol I_\theta^{-1},
\]
so Wald intervals constructed from $\hat{\boldsymbol\theta}^{(2)}$ and $(\boldsymbol M^{(2)})^{-1}$ achieve
exact asymptotic $(1-\alpha)$ post-selection coverage.
\end{corollary}

The thinned estimator is implemented in \texttt{ltpoisson} (\texttt{fit\_thinned} and \texttt{select\_thinned});
the price of exact post-selection validity is a predictable $(1-\gamma)^{-1/2}$ inflation of interval width
(for $\gamma=0.30$, about $19.5\%$).

\subsection{Choice of the tuning parameters}\label{sec:cv}

The tuning parameters $(h,c,\kappa)$ are chosen by blocked $K$-fold cross-validation: the series is cut
into blocks of seven consecutive days, block $k$ is assigned to fold $k \bmod K$, and the model is refitted
with $w_t=0$ on the held-out fold. Because the trend is defined on every day, predictions for held-out days
are obtained by the penalty-based interpolation of $\boldsymbol a$ and $\boldsymbol b$; the criterion is the held-out Poisson
deviance. A coordinate search over $h\in\{30,60,120,240\}$, $c\in\{\infty,0.35,0.7,1.4\}$ and
$\kappa\in\{1,10,100\}$ ($c=\infty$ meaning ``no jumps''; first $(h,c)$ at $\kappa=1$, then $\kappa$, then
$(h,c)$ again if $\kappa$ has changed) evaluates 18--33 grid points, i.e.\ 90--165 fits, which take
well under a minute for seven years of daily data on a laptop (Section~\ref{sec:sim}).

%% file: simulation.tex
\section{Simulation study}\label{sec:sim}

\subsection{Design}

Each replicate consists of $T=2557$ days (seven years) of counts generated from \eqref{eq:model}.
Daily mean temperature follows an annual cycle $12-11\cos\{2\pi(d-15)/365.25\}$\,°C ($d$ = day of the
year) plus a stationary AR(1) anomaly with autocorrelation $0.85$ and innovation standard deviation
$2$\,°C, which reproduces the range and persistence of Budapest temperatures. The true
exposure--lag--response surface, relative to $18$\,°C, has a \emph{delayed cold effect}
(cumulative log-RR $0.012$ per °C below $18$\,°C, smoothly hinged, distributed over lags $1$--$21$ with
a maximum at lag $2$) and an \emph{immediate heat effect} (quadratic above $18$\,°C, cumulative log-RR
$0.27$ at $30$\,°C, distributed over lags $0$--$3$). Day-of-week effects range from $0$ (Monday) to
$-0.33$ (Sunday) on the log scale. Four scenarios differ in the latent trend:
\begin{description}\setlength{\itemsep}{0pt}
\item[S1 (smooth)] $\log q_t=\log 15+0.15\,t/T+0.05\sin(2\pi t/1096)$;
\item[S2 (jumps)] S1 plus a temporary drop of $-0.30$ for 60 days (days 400--459, ``under-registration''),
a permanent shift of $+0.12$ from day 900 (``change of practice'') and a pandemic-like drop of $-0.45$ at
day 1900 followed by an exponential recovery of $+0.30$ with time constant 60 days;
\item[S3 (hard)] S2 plus winter epidemics not related to temperature (Gaussian waves of amplitude
$0.15$ on the log scale centred on 1 February, standard deviation 15 days) and negative-binomial
overdispersion (gamma frailty with shape 50, i.e.\ $\phi\approx1.3$);
\item[S4 (low counts)] S2 with a baseline of 3 instead of 15 events per day.
\item[S5 (sharp breaks)] S1 with three abrupt structural shifts aligned with winter cold and spring
  warming ramps: a permanent catchment expansion of $+0.55$ at day 400 (early February), a 45-day winter
  ward closure of $-0.65$ (days 1120--1164), and a spring drop of $-0.60$ at day 1900 followed by a sharp
  reopening of $+0.35$ at day 1975.
\end{description}
The pandemic-like drop falls in early April, when temperature rises steeply, so that the mechanism of
Proposition~\ref{prop:leakage} is active. Fifty replicates were generated per scenario.

All exposure models use the same cross-basis (cubic P-spline in temperature with 6 basis functions on
$[-15,35]$\,°C, B-splines with 6 basis functions in $\log(1+\ell)$, $\ell=0,\ldots,21$, second-order
difference penalties). The methods compared are
\begin{description}\setlength{\itemsep}{0pt}
\item[LTP] the proposed model, $(h,c,\kappa)$ chosen by blocked 5-fold CV (Section~\ref{sec:cv});
\item[LTP-smooth] the same without jump component ($c=\infty$), $(h,\kappa)$ chosen by CV;
\item[NS-DLNM] Poisson regression with a natural cubic spline of time with 7 df per year, day of week and
holidays \citep{Bhaskaran13,Gasparrini10}, $\kappa$ chosen by CV;
\item[Strata-DLNM] time-stratified model with year $\times$ month $\times$ day-of-week strata
\citep{Armstrong14}, $\kappa$ chosen by CV;
\item[LC-EM] the algorithm of \citet{Lovas19} with $\alpha=\beta=1$ as published, applied to the 22-day
moving average of temperature, whose link function is then comparable with the cumulative relative risk.
\end{description}
Performance measures are the root mean squared error of the cumulative log-RR over the grid
$x\in[-5,30]$\,°C (RMSE$_f$), the RMSE of the centred log latent trend (RMSE$_q$), the coverage and width of
pointwise 95\% intervals for the cumulative log-RR at $x\in\{-5,0,25,30\}$\,°C and, for LTP, the recall and
precision of the detected level shifts (a detected jump counts if it lies within seven days of a true one).

\subsection{Results}

\input{simulation_results}

%% file: simulation_results.tex
\begin{figure}[!ht]
\centering
\includegraphics[width=\textwidth]{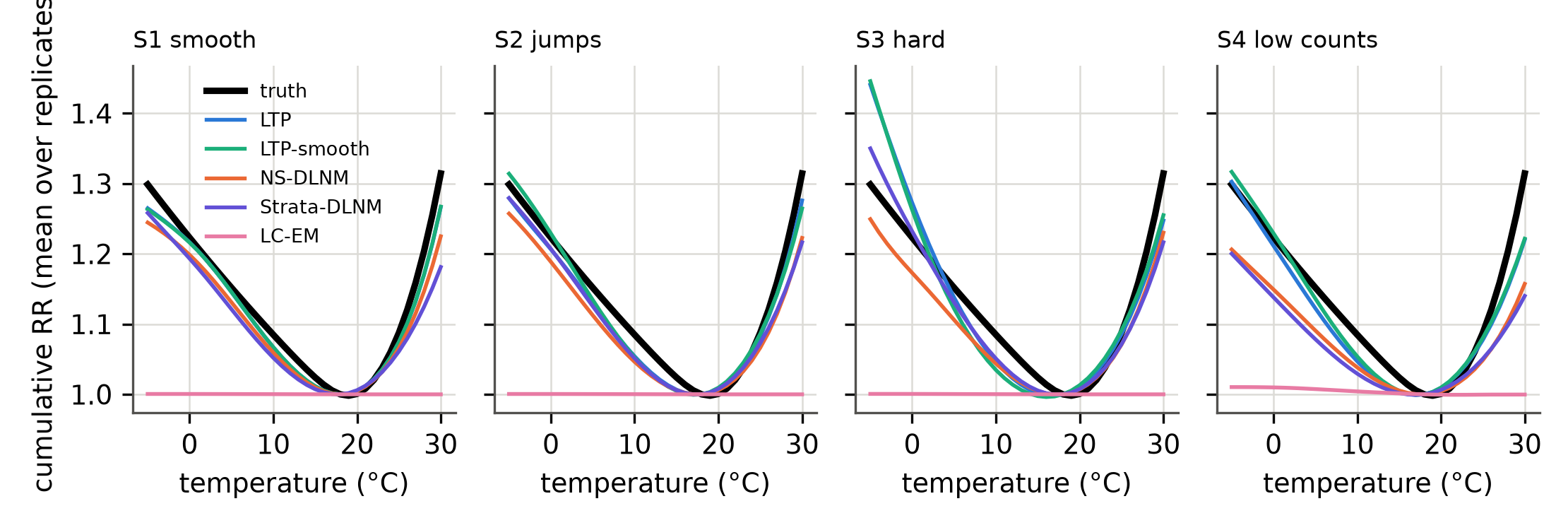}
\caption{Average (over 50 replicates) of the estimated cumulative exposure--response curves in the four scenarios; black:
true curve.}
\label{fig:simcurves}
\end{figure}
\begin{figure}[!ht]
\centering
\includegraphics[width=\textwidth]{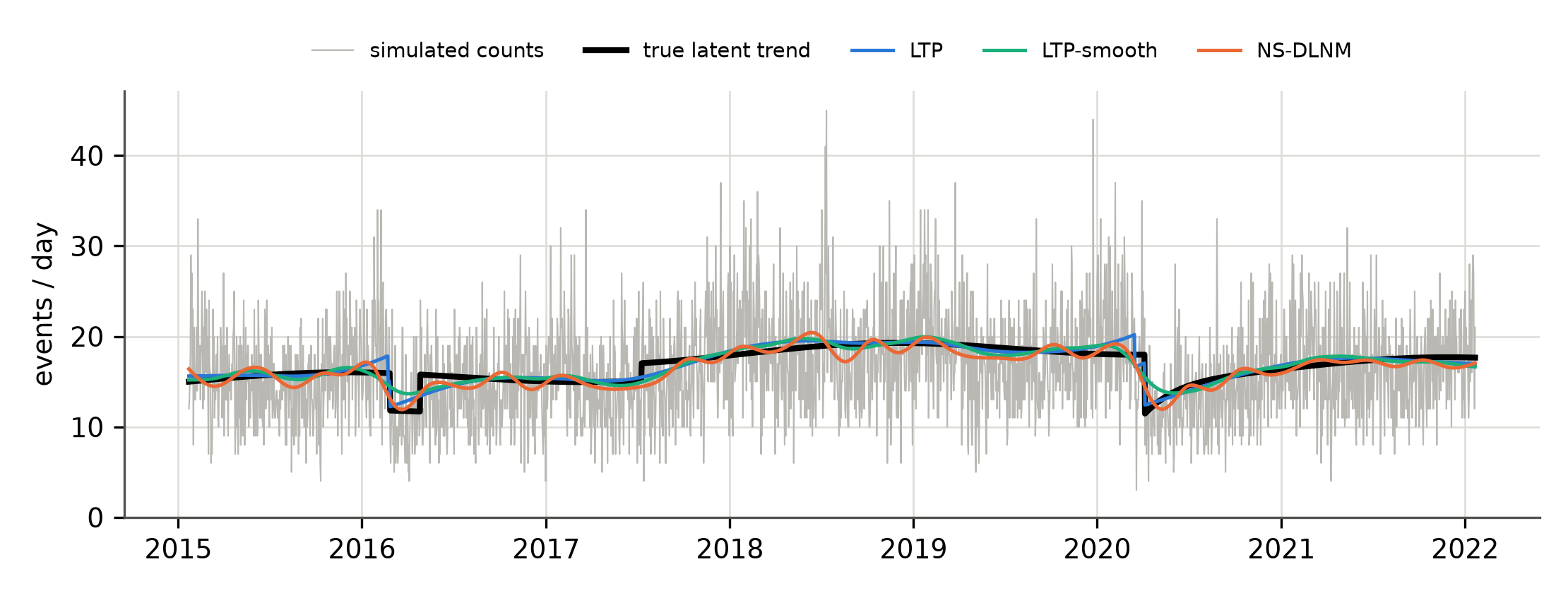}
\caption{One replicate of scenario S3: simulated counts, true latent trend and estimates (trend at the reference
calendar day and reference temperature).}
\label{fig:simtrend}
\end{figure}

Table~\ref{tab:sim} summarises the results; Figure~\ref{fig:simcurves} shows the average estimated
cumulative exposure--response curves and Figure~\ref{fig:simtrend} one replicate of scenario S3.

\begin{table}[!ht]
\centering\small
\caption{Simulation results (50 replicates per scenario). RMSE$_f$: root mean squared error of the cumulative
log-RR over $[-5,30]$\,°C; RMSE$_q$: RMSE of the centred log latent trend (not defined for the stratified model);
coverage and average width of pointwise 95\% intervals for the cumulative log-RR.}
\label{tab:sim}
\resizebox{\textwidth}{!}{\input{sim_table}}
\end{table}

\paragraph{Exposure--response.} In all four scenarios the two versions of the latent-trend model have the smallest
error of the exposure--response curve, roughly one half to two thirds of that of the spline-of-time DLNM and
of the time-stratified model (RMSE$_f\times100$ of $2.7$ vs $5.7$ and $5.8$ in S1, $3.2$ vs $5.8$ and $5.5$ in S2,
$4.6$ vs $7.1$ and $6.1$ in S3, $4.8$ vs $10.6$ and $10.1$ in S4), with intervals that are 25--57\% narrower. The gain is mainly due to the
cross-validated choice of the trend flexibility: a fixed 7~df/year spline is too flexible for a smooth trend and
competes with the seasonal temperature signal, which shows in a systematically under-estimated heat effect (mean
error of the cumulative log-RR at $30$\,°C about $-0.07$ in S1--S3 and $-0.13$ in S4; coverage $0.82$ in S1, S2 and S4), and at the same time
too rigid to follow breaks (Figure~\ref{fig:simtrend}). The original EM algorithm with its published
tuning attributes nearly all variation to its random-walk trend and returns an almost flat link function
(RMSE$_f\times100\approx14$ in every scenario).

\paragraph{Latent trend.} The jump component improves the recovery of the latent trend whenever the trend contains
breaks: RMSE$_q\times100$ is $3.7$ for LTP versus $4.6$ for LTP-smooth and $5.4$ for NS-DLNM in S2, and $4.2$ versus
$5.3$ and $7.3$ in S3. In S1, where no jumps are present, the jump penalty almost never activates (0.12 jumps per
replicate on average) and LTP and LTP-smooth coincide. With 15 events per day about half of the true breaks are
located within $\pm7$ days and two thirds to three quarters of the detected jumps are near a true break; most ``false'' jumps are
additional steps within the gradual recovery after the pandemic-like drop (Figure~\ref{fig:simtrend}). With 3 events per
day (S4) only the large drops are detected.

\paragraph{Coverage.} For S1 and S4 the coverage of the LTP intervals is close to nominal ($0.90$--$0.98$). In S2 the
relaxed jump estimator slightly under-covers the cold end ($0.86$--$0.88$ at $x\le 0$\,°C), whereas the smooth-only
version covers in $98\%$ of the replicates: the intervals are conditional on the selected support, and spurious jumps placed in
winter take over part of the cold effect. Applying the paired one-standard-error rule to the jump threshold changed the
selected $c$ in 9 of the 50 replicates and gave practically the same error ($\text{RMSE}_f\times100=3.1$) with coverage $0.92$ and $0.86$
at $-5$ and $0$\,°C. Scenario S3 is deliberately adverse: the non-environmental winter epidemics coincide with the coldest
weeks and are partly attributed to cold by every model whose trend cannot follow them (coverage at $-5$\,°C: $0.44$ for LTP,
$0.66$ for LTP-smooth, $0.82$ for NS-DLNM). The time-stratified model, whose monthly strata absorb the recurrent February
waves, has better coverage but a larger error. Adding two pairs of annual harmonics to LTP improves the coverage at
$-5$\,°C to $0.86$, at the price of a larger error ($\text{RMSE}_f\times100=7.7$), because the harmonics also absorb part
of the genuinely seasonal temperature effect. Seasonal confounders that are unrelated to the exposure but share its
seasonality therefore have to be handled by external information (for instance influenza surveillance counts as
covariates), not by the trend.

\paragraph{Computation.} A complete fit including cross-validation over the tuning grid took 8--20 seconds on one CPU
core; a single fit with given tuning parameters takes well below one second.

\begin{figure}[!ht]
\centering
\includegraphics[width=\textwidth]{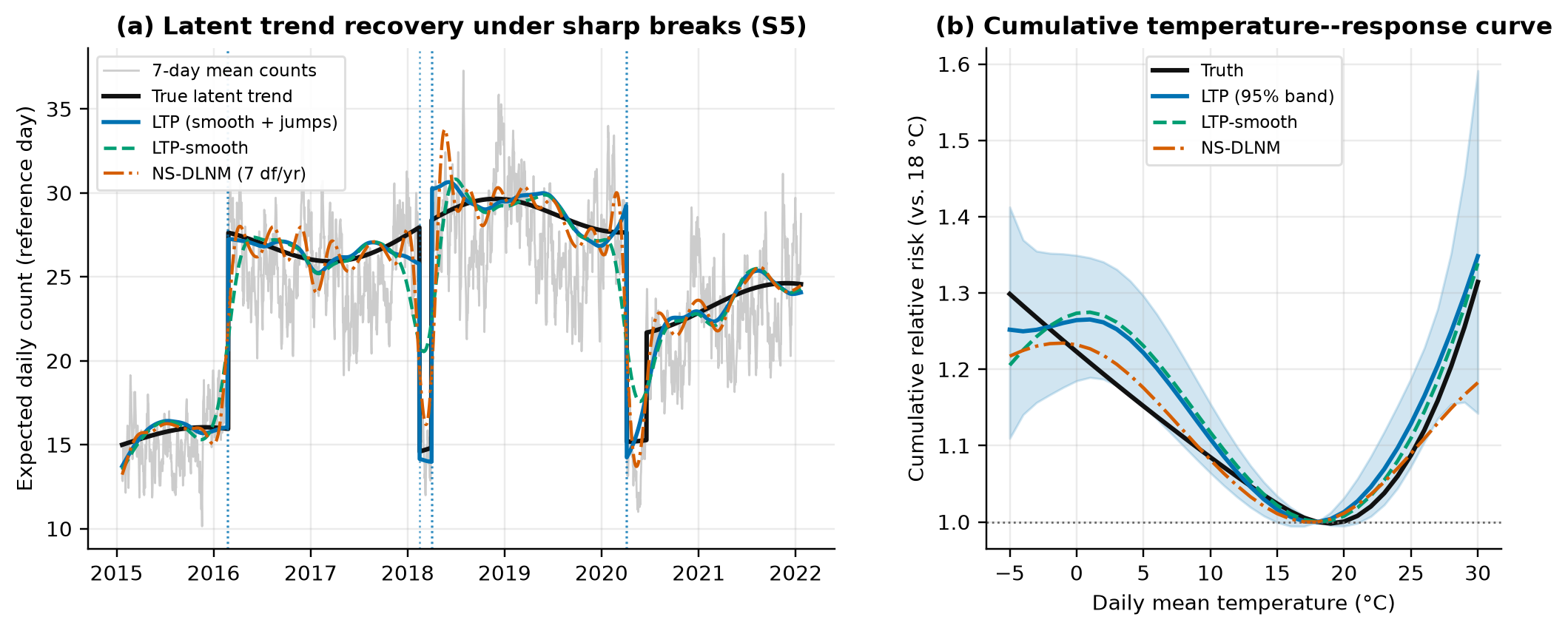}
\caption{One replicate of scenario S5 (sharp coincident breaks). Left: 7-day mean counts (grey), true log latent
trend (black), \texttt{LTP} (blue; dashed lines mark detected breaks), smooth-only \texttt{LTP-smooth} (green),
and 7 df/year \texttt{NS-DLNM} (orange). Right: corresponding cumulative temperature--response curves (95\%
pointwise band for \texttt{LTP}).}
\label{fig:sims5}
\end{figure}

\paragraph{Targeted ablations: coincident sharp breaks (S5) and Poisson thinning (S2).}
Table~\ref{tab:ablation} reports two additional 50-replicate experiments (\texttt{experiments/run\_jump\_ablation.py}),
and Figure~\ref{fig:sims5} illustrates one replicate of S5.
In S5, where large structural shifts occur during winter cold and steep spring warming, a smooth-only trend cannot
follow the breaks without absorbing the temperature signal (Proposition~\ref{prop:leakage}): \texttt{LTP} cuts the
exposure--response error by 41\% relative to \texttt{LTP-smooth} ($\text{RMSE}_f\times100$: $2.4$ vs $4.0$, and $6.9$
for \texttt{NS-DLNM}), reduces the latent-trend error more than threefold ($\text{RMSE}_q\times100$: $2.6$ vs $8.5$),
and raises cold-tail coverage from $0.70$ (\texttt{LTP-smooth}) and $0.58$ (\texttt{NS-DLNM}) to $0.90$ at $-5$\,°C
and $0.96$ at $0$\,°C, with $98\%$ jump recall and $83\%$ precision.
In S2, applying Poisson data thinning (\texttt{LTP-thin}, $\gamma=0.30$; Corollary~\ref{cor:thinning}) lifts the
cold-tail coverage from $0.88$ and $0.86$ (unthinned \texttt{LTP}) to $0.94$ and $0.90$, while keeping
$\text{RMSE}_f\times100=3.4$ and widening the $-5$\,°C interval only modestly from $0.18$ to $0.19$.

\begin{table}[!ht]
\centering\small
\caption{Targeted ablations (50 replicates): sharp coincident breaks (S5) comparing \texttt{LTP} against
\texttt{LTP-smooth} and standard baselines, and Poisson-thinned post-selection inference (\texttt{LTP-thin},
$\gamma=0.30$) on S2.}
\label{tab:ablation}
\resizebox{\textwidth}{!}{\input{jump_ablation_table}}
\end{table}

%% file: sim_table.tex
\begin{tabular}{llrrrrrrrr}
\hline
Scenario & Method & RMSE$_f$ & RMSE$_q$ & \multicolumn{4}{c}{Coverage of 95\% CI at $x=$} & \multicolumn{2}{c}{CI width} \\
 & & $\times100$ & $\times100$ & $-5$ & $0$ & $25$ & $30$ & $-5$ & $30$ \\
\hline
S1 smooth & LTP & 2.7 & 1.5 & 0.92 & 0.94 & 0.90 & 0.90 & 0.17 & 0.28 \\
 & LTP-smooth & 2.7 & 1.5 & 0.94 & 0.94 & 0.90 & 0.88 & 0.17 & 0.28 \\
 & NS-DLNM & 5.7 & 4.7 & 0.96 & 0.94 & 0.86 & 0.82 & 0.38 & 0.38 \\
 & Strata-DLNM & 5.8 & -- & 0.98 & 1.00 & 0.88 & 0.80 & 0.37 & 0.42 \\
 & LC-EM & 14.3 & 28.8 & -- & -- & -- & -- & -- & -- \\
\hline
S2 jumps & LTP & 3.2 & 3.7 & 0.88 & 0.86 & 0.94 & 0.94 & 0.18 & 0.27 \\
 & LTP-smooth & 3.0 & 4.6 & 0.98 & 0.98 & 1.00 & 0.98 & 0.23 & 0.29 \\
 & NS-DLNM & 5.8 & 5.4 & 0.94 & 0.94 & 0.96 & 0.82 & 0.36 & 0.36 \\
 & Strata-DLNM & 5.5 & -- & 1.00 & 0.98 & 0.94 & 0.82 & 0.35 & 0.42 \\
 & LC-EM & 14.3 & 28.4 & -- & -- & -- & -- & -- & -- \\
\hline
S3 jumps + epidemics + overdisp. & LTP & 4.6 & 4.2 & 0.44 & 0.64 & 0.96 & 0.90 & 0.19 & 0.30 \\
 & LTP-smooth & 5.0 & 5.3 & 0.66 & 0.86 & 1.00 & 0.92 & 0.25 & 0.33 \\
 & NS-DLNM & 7.1 & 7.3 & 0.82 & 0.94 & 1.00 & 0.92 & 0.40 & 0.42 \\
 & Strata-DLNM & 6.1 & -- & 0.94 & 0.98 & 0.92 & 0.84 & 0.38 & 0.47 \\
 & LC-EM & 14.3 & 32.4 & -- & -- & -- & -- & -- & -- \\
\hline
S4 jumps, 3/day & LTP & 4.8 & 6.4 & 0.96 & 0.94 & 0.98 & 0.90 & 0.32 & 0.45 \\
 & LTP-smooth & 4.6 & 6.5 & 0.98 & 0.94 & 0.98 & 0.90 & 0.34 & 0.45 \\
 & NS-DLNM & 10.6 & 10.0 & 0.92 & 0.96 & 0.88 & 0.82 & 0.74 & 0.67 \\
 & Strata-DLNM & 10.1 & -- & 0.94 & 0.92 & 0.96 & 0.86 & 0.73 & 0.71 \\
 & LC-EM & 13.9 & 39.3 & -- & -- & -- & -- & -- & -- \\
\hline
\end{tabular}

%% file: jump_ablation_table.tex
\begin{tabular}{llrrrrrrr}
\toprule
Scenario & Method & $\text{RMSE}_f\times100$ & $\text{RMSE}_q\times100$ & Cov($-5$) & Cov($0$) & Cov($25$) & Cov($30$) & Width($-5$) \\
\midrule
S5 (sharp breaks) & LTP & 2.4 & 2.6 & 0.90 & 0.96 & 0.98 & 0.88 & 0.15 \\
 & LTP-smooth & 4.0 & 8.5 & 0.70 & 0.86 & 0.96 & 0.90 & 0.20 \\
 & NS-DLNM & 6.9 & 7.5 & 0.58 & 0.76 & 0.90 & 0.86 & 0.31 \\
 & Strata-DLNM & 5.0 & -- & 0.86 & 0.96 & 0.94 & 0.84 & 0.30 \\
\midrule
S2 (thinning, $\gamma=0.30$) & LTP-thin & 3.4 & 5.2 & 0.94 & 0.90 & 0.94 & 0.80 & 0.19 \\
\bottomrule
\end{tabular}

%% file: application.tex
\section{Application: emergency-department registrations in Budapest}\label{sec:app}

\begin{figure}[!ht]
\centering
\includegraphics[width=\textwidth]{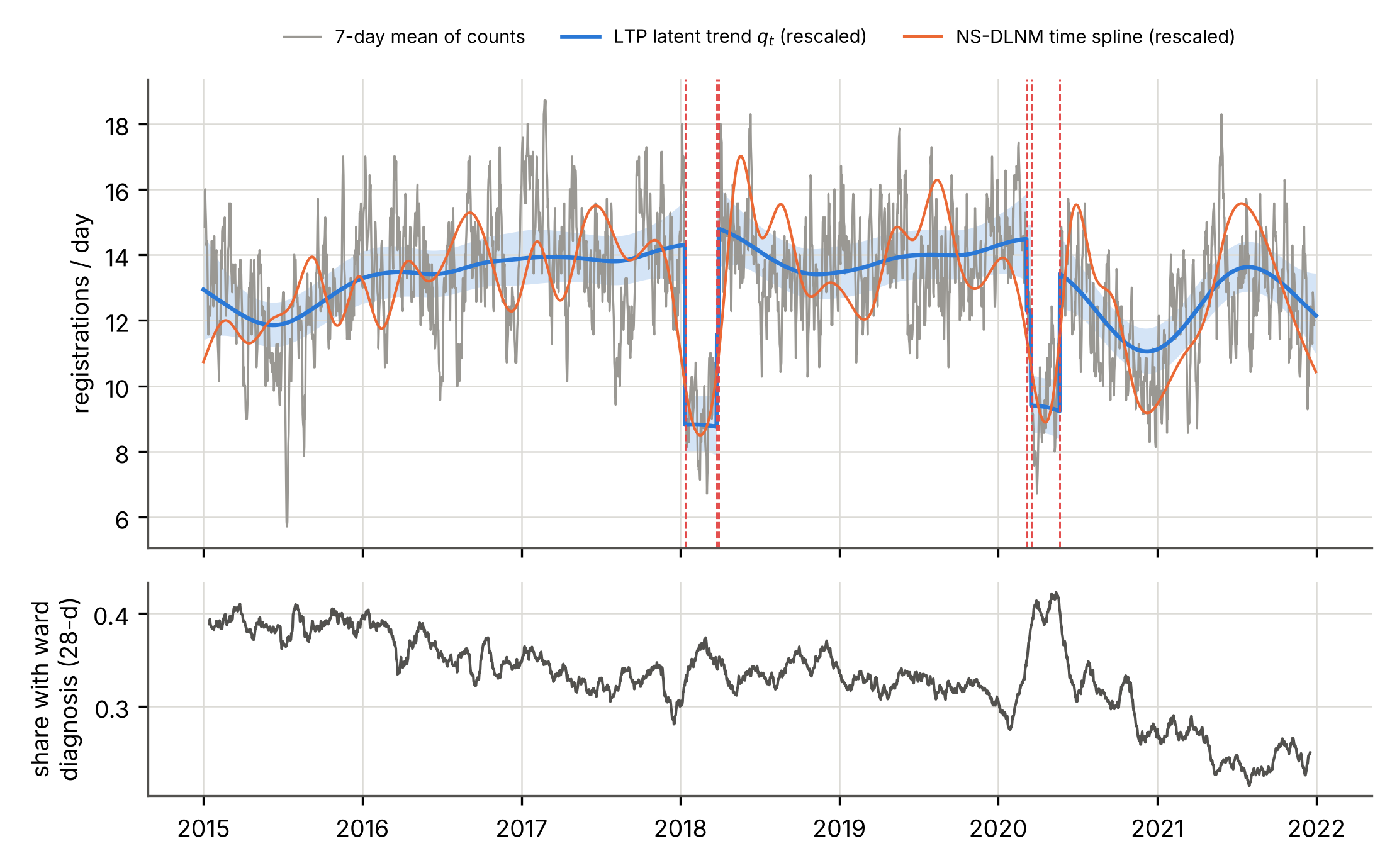}
\caption{Circulatory ED registrations, Budapest 2015--2021. Upper panel: 7-day mean of the counts (grey), latent
trend of the proposed model with 95\% pointwise band (blue; rescaled to the mean level), and the 7 df/year
spline of time of NS-DLNM (orange); dashed lines mark the estimated level shifts. Lower panel: share of records
with a ward-level diagnosis (28-day mean), an indicator of documentation practice.}
\label{fig:app}
\end{figure}

The data are the daily numbers of registrations at the emergency department of a Budapest
university hospital between 1 January 2015 and 31 December 2021 ($T=2557$ days), classified by the
ICD-10 code of the ED diagnosis, together with the daily mean temperature measured in Budapest.
Three series are analysed here: all registrations (mean 81.7 per day), circulatory diseases
(I00--I99, 13.1 per day) and respiratory diseases (J00--J99, 4.5 per day). The series start
abruptly in January 2015, when registration becomes complete; the share of records with a
ward-level diagnosis, a by-product of documentation practice, decreases from 39\% in 2015 to 25\% in
2021 (Figure~\ref{fig:app}, lower panel). A detailed medical-meteorological analysis of these data,
including pressure changes, humidity, air pollution and weather fronts, is reported separately; here the
model contains only calendar effects and temperature (lags 0--21, reference 18\,°C), and the purpose is
to illustrate the behaviour of the latent trend.

For circulatory registrations, cross-validation selected $h=60$ days, $c=0.35$ and $\kappa=100$. The
active-set algorithm found six level shifts (Figure~\ref{fig:app}): a drop of 38\% on 12 January 2018
followed by a return to the previous level in two steps at the end of March 2018, two steps in the first
half of March 2020 (together $-35\%$, the onset of the COVID-19 pandemic and the associated reorganisation
of acute care) and a partial recovery on 22 May 2020. The same January and March 2018 dates, and steps within a few days of the March and May 2020 dates, were
selected independently for all registrations (with additional steps on 6 February 2019 and on 2 June 2020) and, among other shifts, for
respiratory registrations, which supports their interpretation as changes of the registration process
rather than as weather-related variation. For respiratory diseases the jump component, combined with a large
smoothing bandwidth ($h=240$), also captured the onsets and ends of winter epidemic seasons.

\begin{figure}[!ht]
\centering
\includegraphics[width=0.55\textwidth]{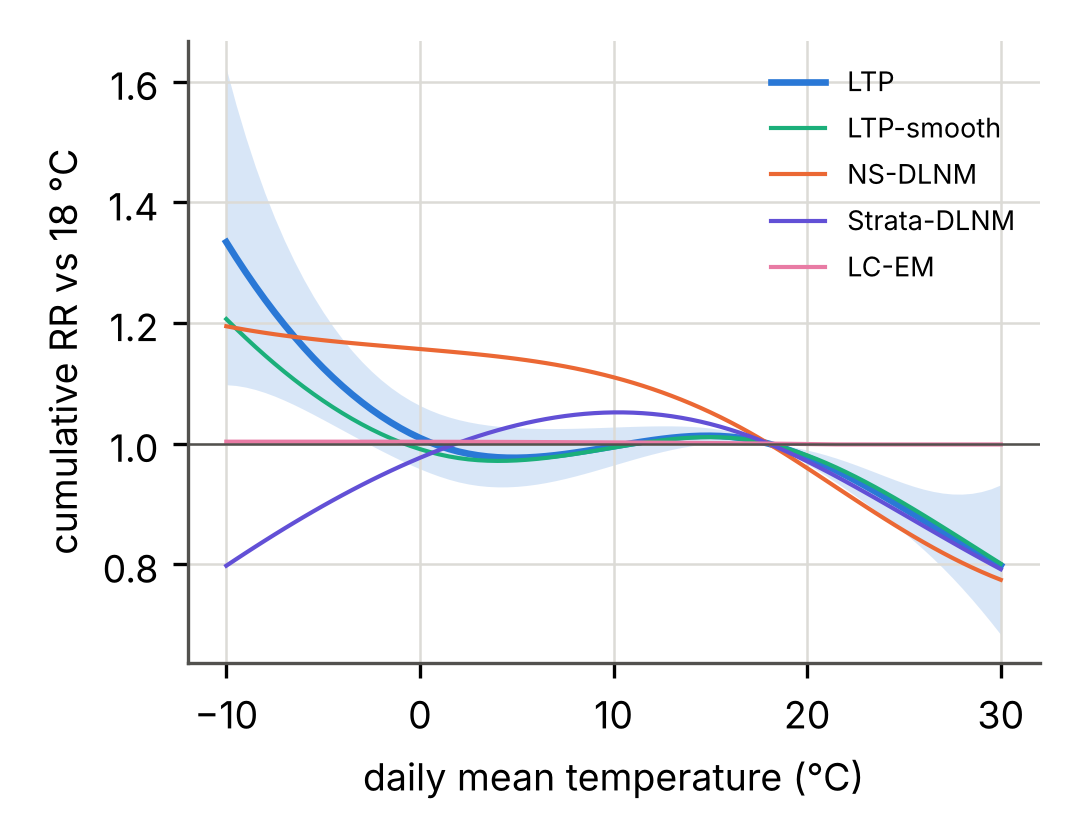}
\caption{Cumulative temperature--response curves (lags 0--21, relative to 18\,°C) for circulatory ED registrations
estimated by the five methods; 95\% band for the proposed model.}
\label{fig:appcurve}
\end{figure}

The spline of time with 7 df per year cannot follow the January 2018 break: it starts to decrease several
weeks earlier and overshoots after the return (Figure~\ref{fig:app}). The consequence for the
exposure--response curve is visible in Figure~\ref{fig:appcurve}: the NS-DLNM curve for circulatory
registrations is shifted upwards between $0$ and $15$\,°C, i.e.\ the moderate-cold part of the winter of 2018,
when registrations were low because of the break, is fitted by the time spline and the remaining residual is
absorbed by the temperature term. The LTP and LTP-smooth curves are close to each other, with a monotone
increase of risk below about 0\,°C (cumulative RR $1.33$, 95\% CI $1.10$--$1.62$, at $-10$\,°C vs 18\,°C). The
time-stratified model produces an implausible decreasing risk below 10\,°C; with monthly strata, the
January--March 2018 drop is confounded with the coldest months of that year. The original EM algorithm with
the published tuning ($\alpha=\beta=1$) attributes essentially all variation to its very flexible trend
$f_t^2$ and returns a flat link function.

Table~\ref{tab:appcv} compares the out-of-sample (blocked five-fold) Poisson deviance. The proposed model
predicts held-out weeks best for all three series; the gain is largest for all registrations, where the
level shifts are most pronounced. (The time-stratified model is omitted from the table: its year--month--weekday strata contain only four or
five days each, so a held-out day is predicted from the remaining three or four days of its stratum, and the
held-out deviance mainly reflects the variance of the stratum effects rather than the exposure model.)

\begin{table}[!ht]
\centering
\caption{Mean held-out Poisson deviance per day (blocked five-fold cross-validation; smaller is better).}
\label{tab:appcv}
\input{app_cv}
\end{table}

%% file: app_cv.tex
\begin{tabular}{lrrr}
\hline
Outcome & LTP & LTP-smooth & NS-DLNM \\
\hline
All registrations & 1.4068 & 1.5663 & 1.4899 \\
Circulatory (I00--I99) & 1.1449 & 1.1742 & 1.1662 \\
Respiratory (J00--J99) & 1.2191 & 1.2248 & 1.2230 \\
\hline
\end{tabular}

%% file: discussion.tex
\section{Discussion}\label{sec:disc}

The latent-trend Poisson model replaces the smooth function of time of standard time-series
regression by a smooth component plus a sparse set of level shifts, estimated jointly with
penalised distributed-lag exposure terms in one convex criterion. The separation of trend and
environment that motivated the product model of \citet{Lovas19} becomes a property of the
criterion (Theorem~\ref{thm:unique}) rather than of an iterative scheme, the solution is computed
exactly at a cost linear in the length of the series, and the level shifts are interpretable
outputs: in the application they date changes of data collection and the onset of the pandemic.

\paragraph{When do jumps matter?} Proposition~\ref{prop:leakage} and the simulations give a
consistent picture. If the tuning of a smooth trend is itself data-driven, as with the
cross-validated Whittaker trend used here, a smooth trend already removes most of the bias that a
fixed 7~df/year spline leaves; this is visible in the strong performance of the smooth-only ablation.
The jump component improves the recovery of the latent trend itself and the exposure estimates when
structural changes coincide with systematic exposure changes or are accompanied by additional
non-environmental variation, as in scenarios S3 and S5 (in S5 cutting exposure $\text{RMSE}_f$ by 41\%
and trend $\text{RMSE}_q$ more than threefold relative to \texttt{LTP-smooth}), although in S3 no trend-based method removes the
confounding by winter epidemics. Its main practical benefit is that the analyst does not
have to choose between a trend that is too rigid to follow a break and one that is so flexible that
it competes with the exposure.

\paragraph{Limitations.} In the unthinned relaxed fit, intervals are conditional on the selected jump support
and on the tuning parameters, which explains the slight cold-tail under-coverage observed in scenario S2;
a one-standard-error rule for the jump threshold did not remove it. Corollary~\ref{cor:thinning} resolves this
post-selection uncertainty rigorously under the Poisson model via data thinning (\texttt{select\_thinned} in
\texttt{ltpoisson}), restoring nominal coverage at the cost of a modest $(1-\gamma)^{-1/2}$ width increase.
The Poisson working likelihood with a Pearson dispersion handles overdispersion,
but residual autocorrelation is not modelled; for the lags used here this is usually minor
\citep{Bhaskaran13}, and a sandwich estimator with a Newey--West correction is a straightforward
extension. Theorem~\ref{thm:asymp} establishes asymptotic normality under $\beta$-mixing exposures given
$o(\min(h_T,T^{1/2}))$ jump localisation; proving this localisation rate directly for the joint fused-lasso
Poisson estimator (extending \citealp{Harchaoui10,MammenvdGeer97}) remains an interesting theoretical question.
Finally, the method separates non-environmental from environmental
variation only to the extent that the two operate on different time scales; seasonal patterns that are
not caused by the measured exposures (for example influenza epidemics) remain a confounder that has to be
addressed by additional covariates.

\paragraph{Extensions.} Several outcomes recorded in the same hospital share their structural changes;
a group-lasso penalty on the jumps of several series would borrow strength across outcomes and give a
common dating of breaks. Interactions of exposures (temperature $\times$ pollution), effect modification by
age through varying-coefficient terms, and an extension to multi-site data with site-specific trends and
pooled exposure effects fit into the same convex framework. The Python package \texttt{ltpoisson}
implements the model, both solvers, the cross-validation and the competing methods used in this paper.

%% file: appendix.tex
\section{Proofs}\label{app:proofs}

\paragraph{Proof of Proposition~\ref{prop:existence}.}
$\ell$ is a sum of convex functions $\eta\mapsto e^{\eta}-N_t\eta$ composed with the linear map
$(\boldsymbol a,\boldsymbol\delta,\boldsymbol\theta)\mapsto\boldsymbol\eta$, and the penalties are convex; hence $F$ is a
closed proper convex function. By \citet[Theorem 27.1]{Rockafellar70} the set of minimisers is non-empty and
bounded if the recession function $F0^+$ is positive for every non-zero direction
$\boldsymbol d=(\boldsymbol d_a,\boldsymbol d_\delta,\boldsymbol d_\theta)$. With $\boldsymbol u=\boldsymbol d_a+\boldsymbol C\boldsymbol d_\delta+\boldsymbol Z\boldsymbol d_\theta$,
\[
F0^+(\boldsymbol d)=\sum_{t\in\mathcal T_+}\rho_t(u_t)+\beta_j\|\boldsymbol d_\delta\|_1+
\begin{cases}0,& \boldsymbol D_2\boldsymbol d_a=\boldsymbol 0,\ \boldsymbol S\boldsymbol d_\theta=\boldsymbol 0,\\ +\infty, &\text{otherwise,}\end{cases}
\qquad
\rho_t(u)=\begin{cases}+\infty,&u>0,\\ -N_tu,&u\le 0.\end{cases}
\]
All terms are non-negative. $F0^+(\boldsymbol d)=0$ forces $\boldsymbol d_\delta=\boldsymbol 0$, $\boldsymbol D_2\boldsymbol d_a=\boldsymbol 0$, $\boldsymbol S\boldsymbol d_\theta=\boldsymbol 0$,
$u_t\le 0$ on $\mathcal T_+$ and $N_tu_t=0$ on $\mathcal T_+$, which Assumption~\ref{ass:A1} rules out unless
$\boldsymbol d=\boldsymbol 0$. Hence $\mathcal M$ is non-empty and compact; it is convex as the minimum set of a convex function.
If two minimisers had different $\eta_t$ for some $t\in\mathcal T_+$, strict convexity of $e^\eta$ would give
their midpoint a strictly smaller value of $\ell$ and no larger penalty, a contradiction. \hfill$\square$

\paragraph{Proof of Theorem~\ref{thm:unique}.}
Let $\boldsymbol x'\in\mathcal M$ and $\boldsymbol d=\boldsymbol x'-\hat{\boldsymbol x}$. Since $\hat{\boldsymbol x}$ lies in the relative interior of
the convex set $\mathcal M$, there is $\varepsilon>0$ such that $\hat{\boldsymbol x}+s\boldsymbol d\in\mathcal M$ for all
$s\in[-\varepsilon,1]$. On this segment $F$ is constant; as $F$ is a sum of convex functions, each summand is affine
on the segment. (a) By Proposition~\ref{prop:existence} and $w_t>0$ for all $t$,
$\boldsymbol u=\boldsymbol d_a+\boldsymbol C\boldsymbol d_\delta+\boldsymbol Z\boldsymbol d_\theta=\boldsymbol 0$.
(b) A convex quadratic form is affine along a line only if it vanishes in the direction of the line, so
$\boldsymbol D_2\boldsymbol d_a=\boldsymbol 0$ and $\boldsymbol S\boldsymbol d_\theta=\boldsymbol 0$, i.e.\ $\boldsymbol d_a=\alpha\boldsymbol 1+\beta\boldsymbol\tau$ and
$\boldsymbol d_\theta=\boldsymbol V_0\boldsymbol\gamma$. (c) For $j\notin\hat A$ the summand $s\mapsto\beta_j|s\,d_{\delta,j}|$ is affine on
$[-\varepsilon,1]$ only if $d_{\delta,j}=0$. Applying $\boldsymbol D_1$ to (a) and using $\boldsymbol D_1\boldsymbol C=\boldsymbol I$ and
$\boldsymbol D_1\boldsymbol\tau=\boldsymbol 1$ gives $\boldsymbol d_\delta=-\beta\boldsymbol 1-\boldsymbol D_1\boldsymbol Z\boldsymbol V_0\boldsymbol\gamma$; by (c) the rows $j\notin\hat A$ of
$[\boldsymbol 1,\boldsymbol D_1\boldsymbol Z\boldsymbol V_0](\beta,\boldsymbol\gamma^\top)^\top$ vanish, and the rank condition yields $\beta=0$,
$\boldsymbol\gamma=\boldsymbol 0$. Then $\boldsymbol d_\delta=\boldsymbol 0$, $\boldsymbol d_\theta=\boldsymbol 0$ and, by (a), $\alpha\boldsymbol 1=\boldsymbol 0$. Hence $\boldsymbol d=\boldsymbol 0$.
\hfill$\square$

\paragraph{Proof of Theorem~\ref{thm:algorithm}.}
(i) For $(\boldsymbol a,\boldsymbol\theta_A)\neq\boldsymbol 0$ the quadratic form of the Hessian is
$\|\boldsymbol W^{1/2}(\boldsymbol a+\boldsymbol Z_A\boldsymbol\theta_A)\|^2+\beta_s\|\boldsymbol D_2\boldsymbol a\|^2+\boldsymbol\theta^\top\boldsymbol S\boldsymbol\theta$; by the argument of
Theorem~\ref{thm:unique} (with $\boldsymbol d_\delta$ restricted to $A$) it vanishes only at $\boldsymbol 0$, so the sub-problem is strictly
convex, its sub-level sets are compact (Proposition~\ref{prop:existence}), and the Hessian is Lipschitz on them. Global
convergence of damped Newton with backtracking and local quadratic convergence then follow from
\citet[Section~9.5.3]{BoydVandenberghe04}. The block $\boldsymbol W+\beta_s\boldsymbol D_2^\top\boldsymbol D_2$ is pentadiagonal and positive
definite ($\boldsymbol x^\top(\cdot)\boldsymbol x=0$ forces $\boldsymbol x$ linear in $t$ and $\boldsymbol W^{1/2}\boldsymbol x=\boldsymbol 0$); its Cholesky factor costs
$O(T)$, the solves with the $|A|+p+1$ right-hand sides $O\{T(|A|+p)\}$, the products $\boldsymbol Z_A^\top\boldsymbol W\boldsymbol Z_A$ and the
Schur complement $O\{T(|A|+p)^2\}$ and its factorisation $O\{(|A|+p)^3\}$. (The software always adds a ridge of $10^{-10}$ to the Schur complement; this keeps the sub-problem
strictly convex also when some $w_t=0$, as for held-out days in cross-validation, without changing the
solution beyond the stated tolerances.)

(ii) The argument follows \citet{Lee07}, who treat a quadratic loss; only convexity and smoothness of the loss are used.
For a sign pattern $(A,\boldsymbol\sigma)$ let $\mathcal O_{\boldsymbol\sigma}=\{\boldsymbol\delta:\operatorname{sign}\delta_j=\sigma_j,\ j\in A;\ \delta_j=0,\ j\notin A\}$
and $f_{\boldsymbol\sigma}$ the smooth sub-problem objective; $f_{\boldsymbol\sigma}=F$ on the closure of $\mathcal O_{\boldsymbol\sigma}$.
\emph{Activation decreases $F$:} the one-sided directional derivative of $F$ at the current point in the direction of
$\sigma_{j^\star}\boldsymbol e_{j^\star}$ is $\sigma_{j^\star}g_{j^\star}+\beta_j=\beta_j-|g_{j^\star}|<0$, hence the minimum of
$f_{\boldsymbol\sigma}$ is strictly below the current value. \emph{Inner steps decrease $F$:} let $\boldsymbol x$ be the current point
(in the closure of $\mathcal O_{\boldsymbol\sigma}$) and $\boldsymbol x^{\rm new}$ the minimiser of $f_{\boldsymbol\sigma}$. If
$\boldsymbol x^{\rm new}$ has consistent signs, $F(\boldsymbol x^{\rm new})=f_{\boldsymbol\sigma}(\boldsymbol x^{\rm new})<F(\boldsymbol x)$. Otherwise let $t_1$ be the
first zero-crossing on the segment; by convexity $f_{\boldsymbol\sigma}(\boldsymbol x+t_1(\boldsymbol x^{\rm new}-\boldsymbol x))<f_{\boldsymbol\sigma}(\boldsymbol x)$, and the
point lies in the closure of $\mathcal O_{\boldsymbol\sigma}$, so the discrete line search returns a point with strictly smaller
$F$ and a strictly smaller support; the inner loop therefore ends after at most $|A|$ passes. \emph{Finiteness:} at the end
of an inner loop the current point minimises $f_{\boldsymbol\sigma}$, hence $F$ over the closure of $\mathcal O_{\boldsymbol\sigma}$. Since
$F$ decreases strictly from one outer iteration to the next, no sign pattern can be visited twice, and there are finitely
many patterns. \emph{Optimality:} at termination, stationarity of $f_{\boldsymbol\sigma}$ gives
$\partial F/\partial\boldsymbol a=\boldsymbol 0$, $\partial F/\partial\boldsymbol\theta=\boldsymbol 0$ and $g_j=-\beta_j\sigma_j$ for $j\in A$, while
$|g_j|\le\beta_j$ for $j\notin A$; thus $\boldsymbol 0\in\partial F$, and by convexity the point is a global minimiser.
(In floating-point arithmetic the inner problems are solved to a relative tolerance of $10^{-10}$ and the KKT test uses
a relative tolerance of $10^{-6}$; the attained violation is reported by the software.) \hfill$\square$

\paragraph{Proof of Proposition~\ref{prop:leakage}.}
One penalised IRLS step from the truth solves the penalised least-squares problem with working response
$\boldsymbol\eta_0+\boldsymbol W^{-1}(\boldsymbol N-\boldsymbol\mu_0)$; its deterministic part is obtained by replacing the working response
by $\boldsymbol\eta_0=\boldsymbol a_0+\boldsymbol b_0+\boldsymbol Z\boldsymbol\theta_0$. Minimising
$\|\boldsymbol W^{1/2}(\boldsymbol\eta_0-\boldsymbol a-\boldsymbol C_A\boldsymbol\delta_A-\boldsymbol Z\boldsymbol\theta)\|^2+\beta_s\|\boldsymbol D_2\boldsymbol a\|^2+\boldsymbol\theta^\top\boldsymbol S\boldsymbol\theta$
over $\boldsymbol a$ gives $\boldsymbol a=\boldsymbol P_a(\boldsymbol\eta_0-\boldsymbol C_A\boldsymbol\delta_A-\boldsymbol Z\boldsymbol\theta)$ and the profiled criterion
$\boldsymbol e^\top\boldsymbol Q\boldsymbol e+\boldsymbol\theta^\top\boldsymbol S\boldsymbol\theta$ with $\boldsymbol e=\boldsymbol\eta_0-\boldsymbol C_A\boldsymbol\delta_A-\boldsymbol Z\boldsymbol\theta$ and the symmetric positive
semi-definite $\boldsymbol Q=\boldsymbol W-\boldsymbol W(\boldsymbol W+\beta_s\boldsymbol D_2^\top\boldsymbol D_2)^{-1}\boldsymbol W$. Profiling $\boldsymbol\delta_A$ replaces $\boldsymbol Q$ by $\boldsymbol R_A$,
and the normal equations $(\boldsymbol Z^\top\boldsymbol R_A\boldsymbol Z+\boldsymbol S)\hat{\boldsymbol\theta}=\boldsymbol Z^\top\boldsymbol R_A\boldsymbol\eta_0$ give \eqref{eq:leak}.
If the true jumps are in $A$, $\boldsymbol b_0=\boldsymbol C_A\boldsymbol\delta_0$ and $\boldsymbol R_A\boldsymbol C_A=\boldsymbol 0$. For $A=\emptyset$,
$\boldsymbol R_\emptyset=\boldsymbol Q=\boldsymbol W(\boldsymbol I-\boldsymbol P_a)$; $(\boldsymbol I-\boldsymbol P_a)\boldsymbol b_0$ is the residual of a Whittaker smoother applied to a
step, whose equivalent kernel has width of order $h$ \citep{Whittaker23,EilersMarx96}. \hfill$\square$

\paragraph{Proof of Lemma~\ref{lem:smoother}.}
(i) By definition of $\boldsymbol P_a=(\boldsymbol W+\beta_s\boldsymbol D_2^\top\boldsymbol D_2)^{-1}\boldsymbol W$,
the vector $\boldsymbol P_a\boldsymbol a_0$ minimises
$\boldsymbol u\mapsto\|\boldsymbol W^{1/2}(\boldsymbol a_0-\boldsymbol u)\|_2^2+\beta_s\|\boldsymbol D_2\boldsymbol u\|_2^2$
over $\R^T$, and the minimum value equals
$\boldsymbol a_0^\top\boldsymbol W(\boldsymbol I-\boldsymbol P_a)\boldsymbol a_0=\boldsymbol a_0^\top\boldsymbol Q\boldsymbol a_0=\|\boldsymbol Q^{1/2}\boldsymbol a_0\|_2^2$.
Evaluating the objective at $\boldsymbol u=\boldsymbol a_0$ gives
$\|\boldsymbol Q^{1/2}\boldsymbol a_0\|_2^2\le\beta_s\|\boldsymbol D_2\boldsymbol a_0\|_2^2$.
For $a_{0,t}=\alpha(t/T)$ with $\alpha\in C^2[0,1]$, Taylor's theorem gives
$|(\boldsymbol D_2\boldsymbol a_0)_t|=|\alpha((t+2)/T)-2\alpha((t+1)/T)+\alpha(t/T)|\le\|\alpha''\|_\infty T^{-2}$
for every $t=1,\ldots,T-2$, whence $\|\boldsymbol D_2\boldsymbol a_0\|_2^2\le T\|\alpha''\|_\infty^2 T^{-4}=\|\alpha''\|_\infty^2 T^{-3}$
and $\|\boldsymbol Q^{1/2}\boldsymbol a_0\|_2^2\le\bar\mu\,\|\alpha''\|_\infty^2 h_T^4 T^{-3}$.

(ii) Since $\boldsymbol W\succeq w_{\min}\boldsymbol I$, we have
$\boldsymbol W+\beta_s\boldsymbol D_2^\top\boldsymbol D_2\succeq w_{\min}\boldsymbol I+\beta_s\boldsymbol D_2^\top\boldsymbol D_2\succ\boldsymbol 0$,
so inverting both sides yields $(\boldsymbol W+\beta_s\boldsymbol D_2^\top\boldsymbol D_2)^{-1}\preceq\boldsymbol G_{\mathrm{det}}$
and hence $\boldsymbol W^{1/2}\boldsymbol H_a\boldsymbol W^{1/2}=\boldsymbol W(\boldsymbol W+\beta_s\boldsymbol D_2^\top\boldsymbol D_2)^{-1}\boldsymbol W\preceq\boldsymbol W\boldsymbol G_{\mathrm{det}}\boldsymbol W$.
To bound the traces, let $\boldsymbol D_{2,\mathrm{per}}\in\R^{T\times T}$ be the circulant second-difference
matrix obtained by appending two wrap-around rows to $\boldsymbol D_2$. Then
$\boldsymbol D_{2,\mathrm{per}}^\top\boldsymbol D_{2,\mathrm{per}}=\boldsymbol D_2^\top\boldsymbol D_2+\boldsymbol u_1\boldsymbol u_1^\top+\boldsymbol u_2\boldsymbol u_2^\top$
is a rank-2 positive semi-definite perturbation of $\boldsymbol D_2^\top\boldsymbol D_2$. By Weyl's interlacing
theorem, the ordered eigenvalues $\lambda_0\le\cdots\le\lambda_{T-1}$ satisfy
$\lambda_k(\boldsymbol D_2^\top\boldsymbol D_2)\ge\lambda_{k-2}(\boldsymbol D_{2,\mathrm{per}}^\top\boldsymbol D_{2,\mathrm{per}})$
for all $k\ge 2$. The eigenvalues of $\boldsymbol D_{2,\mathrm{per}}^\top\boldsymbol D_{2,\mathrm{per}}$ are
$16\sin^4(\pi j/T)$ ($j=0,\ldots,T-1$), which when sorted in non-decreasing order satisfy
$\lambda_{k-2}(\boldsymbol D_{2,\mathrm{per}}^\top\boldsymbol D_{2,\mathrm{per}})=16\sin^4(\pi m/T)$ with
$m=\lfloor(k-1)/2\rfloor$. For $k\ge 3$ ($m\ge 1$), Jordan's inequality $\sin x\ge 2x/\pi$ on $[0,\pi/2]$ gives
$\lambda_k(\boldsymbol D_2^\top\boldsymbol D_2)\ge 16(2m/T)^4=256(m/T)^4$. Because
$\boldsymbol H_a=(\boldsymbol I+\beta_s\boldsymbol W^{-1/2}\boldsymbol D_2^\top\boldsymbol D_2\boldsymbol W^{-1/2})^{-1}$
and $\boldsymbol W^{-1/2}\boldsymbol D_2^\top\boldsymbol D_2\boldsymbol W^{-1/2}\succeq w_{\max}^{-1}\boldsymbol D_2^\top\boldsymbol D_2$
in eigenvalue order (Ostrowski's congruence theorem), we obtain with $c_1:=256\bar\mu/w_{\max}$
\begin{align*}
\operatorname{tr}(\boldsymbol H_a)
&=\sum_{k=0}^{T-1}\frac{1}{1+\beta_s\lambda_k(\boldsymbol W^{-1/2}\boldsymbol D_2^\top\boldsymbol D_2\boldsymbol W^{-1/2})} \\
&\le 3+\sum_{m=1}^{\lceil T/2\rceil}\frac{2}{1+c_1(h_T m/T)^4}
\le 3+\frac{2T}{h_T c_1^{1/4}}\int_0^\infty\frac{du}{1+u^4}
=3+C_0\frac{T}{h_T},
\end{align*}
where $\int_0^\infty(1+u^4)^{-1}\,du=\pi/(2\sqrt 2)$. The identical calculation with $w_{\min}$ in place of
$\boldsymbol W$ gives $\operatorname{tr}(\boldsymbol G_{\mathrm{det}})\le w_{\min}^{-1}(3+C_0' T/h_T)$. \hfill$\square$

\paragraph{Proof of Theorem~\ref{thm:asymp}.}
We verify each step of the expansion under Assumption~\ref{ass:A2}.

\emph{Step 1: Exponentially-tilted centering.}
Define the constant vector
\[
\boldsymbol\mu_Z^* := \frac{\E\{e^{\boldsymbol z_1^\top\boldsymbol\theta_0}\boldsymbol z_1\}}{\E\{e^{\boldsymbol z_1^\top\boldsymbol\theta_0}\}}
\]
and set $\boldsymbol Z^*:=\boldsymbol Z-\boldsymbol 1(\boldsymbol\mu_Z^*)^\top$. Because $\boldsymbol D_2\boldsymbol 1=\boldsymbol 0$,
we have $\boldsymbol P_a\boldsymbol 1=\boldsymbol 1$, hence $\boldsymbol Q\boldsymbol 1=\boldsymbol 0$ and
$\boldsymbol R_A\boldsymbol 1=\boldsymbol 0$ identically; therefore $\boldsymbol R_A\boldsymbol Z=\boldsymbol R_A\boldsymbol Z^*$.
Moreover, put $q_{0,t}:=\exp(a_{0,t}+b_{0,t}+o_t)$ (deterministic and bounded) and
$\boldsymbol\xi_t^* := \mu_{0,t}\boldsymbol z_t^* = q_{0,t}\,e^{\boldsymbol z_t^\top\boldsymbol\theta_0}\boldsymbol z_t^*$;
by stationarity of $\boldsymbol z_t$, $\E(\boldsymbol\xi_t^*)=\boldsymbol 0$ identically for every $t=1,\ldots,T$.
Since $\boldsymbol\xi_t^*$ is a uniformly bounded measurable function of $\boldsymbol z_t$ scaled by bounded
$q_{0,t}$, Davydov's covariance inequality \citep{Davydov68,Doukhan94} under
$\sum_{m\ge 1}\beta(m)^{\delta/(2+\delta)}<\infty$ yields a constant $C_\xi<\infty$ such that
\[
\sup_{1\le j\le p}\|\operatorname{Cov}(\boldsymbol\xi_{\cdot,j}^*)\|_{\mathrm{op}}
\le\sup_{1\le j\le p}\sum_{m=-\infty}^\infty|\operatorname{Cov}(\xi_{t,j}^*,\xi_{t+m,j}^*)|
\le C_\xi.
\]

\emph{Step 2: Gram convergence and score-covariance equivalence.}
Put $\boldsymbol M_A:=\boldsymbol W^{-1/2}\boldsymbol R_A\boldsymbol W^{-1/2}$, so that
$\boldsymbol 0\preceq\boldsymbol M_A\preceq\boldsymbol I-\boldsymbol H_a\preceq\boldsymbol I$.
By Step~1 and Lemma~\ref{lem:smoother}(ii),
\begin{align*}
\E\Big[\operatorname{tr}\!\big\{T^{-1}(\boldsymbol Z^*)^\top\boldsymbol W^{1/2}\boldsymbol H_a\boldsymbol W^{1/2}\boldsymbol Z^*\big\}\Big]
&\le\frac{1}{T}\E\Big[\operatorname{tr}\!\big\{(\boldsymbol\xi^*)^\top\boldsymbol G_{\mathrm{det}}\boldsymbol\xi^*\big\}\Big] \\
&\le\frac{p\,C_\xi}{T}\operatorname{tr}(\boldsymbol G_{\mathrm{det}})
=O(h_T^{-1})\to 0.
\end{align*}
For the rank-$|A|$ jump projection
$\boldsymbol Q-\boldsymbol R_A=\boldsymbol Q\boldsymbol C_A(\boldsymbol C_A^\top\boldsymbol Q\boldsymbol C_A)^{-1}\boldsymbol C_A^\top\boldsymbol Q$,
the separation $\min_{k\neq l}|\rho_k-\rho_l|>0$ and $\Delta_T=o(T)$ ensure
$\lambda_{\min}(\boldsymbol C_A^\top\boldsymbol Q\boldsymbol C_A)\ge c_2 T$.
Decomposing $\boldsymbol C_A^\top\boldsymbol Q\boldsymbol Z^*=\boldsymbol C_A^\top\boldsymbol\xi^*-\boldsymbol C_A^\top\boldsymbol W^{1/2}\boldsymbol H_a\boldsymbol W^{1/2}\boldsymbol Z^*$,
the first term satisfies $\E(\|\boldsymbol C_A^\top\boldsymbol\xi^*\|_F^2)=O(|A|\,T)$ by the $\beta$-mixing
variance bound for partial sums, while the second satisfies
$\|\boldsymbol C_A^\top\boldsymbol W^{1/2}\boldsymbol H_a\boldsymbol W^{1/2}\boldsymbol Z^*\|_F
\le\|\boldsymbol W^{1/2}\boldsymbol C_A\|_F\|\boldsymbol H_a^{1/2}\boldsymbol W^{1/2}\boldsymbol Z^*\|_F
=O_p(T\sqrt{|A|/h_T})$.
Combining both bounds yields
$T^{-1}(\boldsymbol Z^*)^\top(\boldsymbol Q-\boldsymbol R_A)\boldsymbol Z^*=O_p(|A|/T+|A|/h_T)\to\boldsymbol 0$.
Consequently, $T^{-1}\boldsymbol Z^\top(\boldsymbol W-\boldsymbol R_A)\boldsymbol Z=O_p(h_T^{-1}+|A|/T)\to\boldsymbol 0$.
Since $T^{-1}(\boldsymbol Z^*)^\top\boldsymbol W\boldsymbol Z^*=T^{-1}\sum_{t=1}^T q_{0,t}e^{\boldsymbol z_t^\top\boldsymbol\theta_0}\boldsymbol z_t^*(\boldsymbol z_t^*)^\top\xrightarrow{p}\boldsymbol I_\theta$
by the $\beta$-mixing law of large numbers \citep{Doukhan94}, we conclude
$T^{-1}\boldsymbol Z^\top\boldsymbol R_A\boldsymbol Z\xrightarrow{p}\boldsymbol I_\theta$.
Furthermore, because $\boldsymbol 0\preceq\boldsymbol M_A-\boldsymbol M_A^2\preceq\boldsymbol I-\boldsymbol M_A$,
\[
\boldsymbol 0\preceq T^{-1}\boldsymbol Z^\top(\boldsymbol R_A-\boldsymbol R_A\boldsymbol W^{-1}\boldsymbol R_A)\boldsymbol Z
\preceq T^{-1}(\boldsymbol Z^*)^\top(\boldsymbol W-\boldsymbol R_A)\boldsymbol Z^*\xrightarrow{p}\boldsymbol 0,
\]
so $T^{-1}\boldsymbol Z^\top\boldsymbol R_A\boldsymbol W^{-1}\boldsymbol R_A\boldsymbol Z\xrightarrow{p}\boldsymbol I_\theta$.

\emph{Step 3: Annihilation of smooth, jump-misplacement, and penalty biases.}
Let $\boldsymbol r:=\boldsymbol b_0-\boldsymbol C_A\boldsymbol\delta_0$ be the residual from matching the $K_0$
true jumps to $A$; $\boldsymbol r$ is supported on at most $K_0\Delta_T$ days with
$\|\boldsymbol r\|_\infty\le B:=\max_k|\delta_{0,k}|$.
\begin{itemize}\setlength{\itemsep}{1pt}
\item \emph{Smooth trend bias:} Since $\boldsymbol R_A=\boldsymbol Q^{1/2}\boldsymbol\Pi_A\boldsymbol Q^{1/2}$
  with an orthogonal projection $\boldsymbol\Pi_A$ and $\boldsymbol Q\preceq\boldsymbol W$, Cauchy--Schwarz and
  Lemma~\ref{lem:smoother}(i) yield
  $\|T^{-1/2}\boldsymbol Z^\top\boldsymbol R_A\boldsymbol a_0\|_2\le T^{-1/2}\|\boldsymbol Q^{1/2}\boldsymbol Z\|_F\|\boldsymbol Q^{1/2}\boldsymbol a_0\|_2=O_p(h_T^2 T^{-3/2})=o_p(1)$ for $h_T=o(T^{3/4})$.
\item \emph{Jump-misplacement bias:} Decomposing $\boldsymbol R_A\boldsymbol r=\boldsymbol W\boldsymbol r-\boldsymbol W^{1/2}\boldsymbol H_a\boldsymbol W^{1/2}\boldsymbol r-(\boldsymbol Q-\boldsymbol R_A)\boldsymbol r$
  and using Step~2 ($\|\boldsymbol H_a^{1/2}\boldsymbol W^{1/2}\boldsymbol Z^*\|_F=O_p(\sqrt{T/h_T})$) together with
  $\|\boldsymbol W^{1/2}\boldsymbol r\|_2\le\sqrt{w_{\max}K_0\Delta_T}\,B$ and $\|\boldsymbol W\boldsymbol r\|_1\le w_{\max}K_0\Delta_T B$:
  \begin{align*}
  \big\|T^{-1/2}\boldsymbol Z^\top\boldsymbol R_A\boldsymbol r\big\|_2
  &\le T^{-1/2}\Big\{M_Z\|\boldsymbol W\boldsymbol r\|_1
    +\|\boldsymbol H_a^{1/2}\boldsymbol W^{1/2}\boldsymbol Z^*\|_F\|\boldsymbol W^{1/2}\boldsymbol r\|_2 \\
  &\qquad\qquad +\|(\boldsymbol C_A^\top\boldsymbol Q\boldsymbol C_A)^{-1/2}\boldsymbol C_A^\top\boldsymbol Q\boldsymbol Z^*\|_F\|\boldsymbol Q^{1/2}\boldsymbol r\|_2\Big\},
  \end{align*}
  which is $O_p\big(\Delta_T T^{-1/2}+(\Delta_T/h_T)^{1/2}+(|A|\,\Delta_T/T)^{1/2}\big)=o_p(1)$ because
  $\Delta_T=o(\min(h_T,T^{1/2}))$.
\item \emph{Exposure penalty bias:} $\|T^{-1/2}\boldsymbol S\boldsymbol\theta_0\|_2=O(\kappa_T T^{-1/2})=o(1)$.
\end{itemize}

\emph{Step 4: Conditional Lindeberg--Feller CLT.}
Set $\boldsymbol s_T:=T^{-1/2}\boldsymbol Z^\top\boldsymbol R_A\boldsymbol W^{-1}(\boldsymbol N-\boldsymbol\mu_0)=\sum_{t=1}^T\boldsymbol u_{T,t}(N_t-\mu_{0,t})$
where $\boldsymbol u_{T,t}:=T^{-1/2}(\boldsymbol W^{-1}\boldsymbol R_A\boldsymbol Z)_t$.
Conditionally on $\boldsymbol Z$, the summands are independent with mean $\boldsymbol 0$ and covariance
$\boldsymbol\Sigma_{T\mid Z}:=\phi\,T^{-1}\boldsymbol Z^\top\boldsymbol R_A\boldsymbol W^{-1}\boldsymbol R_A\boldsymbol Z\xrightarrow{p}\phi\boldsymbol I_\theta$ (Step~2).
For the $(2+\nu)$-moment Lyapunov/Lindeberg check, note that
\[
\sum_{t=1}^T\|\boldsymbol u_{T,t}\|_2^2
=T^{-1}\operatorname{tr}(\boldsymbol Z^\top\boldsymbol R_A\boldsymbol W^{-2}\boldsymbol R_A\boldsymbol Z)
\le w_{\min}^{-1}\operatorname{tr}(\boldsymbol\Sigma_{T\mid Z}/\phi)=O_p(1),
\]
and $\max_{1\le t\le T}\|\boldsymbol u_{T,t}\|_2\le T^{-1/2}w_{\min}^{-1/2}\|\boldsymbol M_A\boldsymbol W^{1/2}\boldsymbol Z^*\|_{\infty,2}$;
because $\max_t\|\boldsymbol z_t^*\|_2\le 2M_Z$ and $\sum_t\|(\boldsymbol I-\boldsymbol M_A)\boldsymbol W^{1/2}\boldsymbol Z^*\|_t^2=O_p(T/h_T)$,
we have $\max_t\|\boldsymbol u_{T,t}\|_2=O_p(T^{-1/2}+h_T^{-1/2})\xrightarrow{p}0$.
Hence
\[
\sum_{t=1}^T\E\!\big(\|\boldsymbol u_{T,t}(N_t-\mu_{0,t})\|_2^{2+\nu}\mid\boldsymbol Z\big)
\le C_\nu\Big(\max_{1\le t\le T}\|\boldsymbol u_{T,t}\|_2\Big)^\nu\sum_{t=1}^T\|\boldsymbol u_{T,t}\|_2^2\xrightarrow{p}0.
\]
By the conditional Lindeberg--Feller theorem and bounded convergence over $\boldsymbol Z$,
$\boldsymbol s_T\xrightarrow{d} N(\boldsymbol 0,\phi\boldsymbol I_\theta)$.

\emph{Step 5: Profiled-likelihood expansion and variance consistency.}
Let $\tilde\ell_T(\boldsymbol\theta):=\min_{\boldsymbol a,\boldsymbol\delta_A}\{\ell(\boldsymbol a+\boldsymbol C_A\boldsymbol\delta_A+\boldsymbol Z\boldsymbol\theta+\boldsymbol o)+\frac{\beta_s}{2}\|\boldsymbol D_2\boldsymbol a\|_2^2\}+\frac12\boldsymbol\theta^\top\boldsymbol S\boldsymbol\theta$
be the profiled negative penalised log-likelihood. By the envelope theorem, its gradient at $\boldsymbol\theta_0$
satisfies $-\nabla\tilde\ell_T(\boldsymbol\theta_0)=\boldsymbol Z^\top\{\boldsymbol N-\boldsymbol\mu(\tilde{\boldsymbol\eta}_0)\}-\boldsymbol S\boldsymbol\theta_0$,
where $\tilde{\boldsymbol\eta}_0=\tilde{\boldsymbol a}_0+\boldsymbol C_A\tilde{\boldsymbol\delta}_0+\boldsymbol Z\boldsymbol\theta_0+\boldsymbol o$
minimises the inner problem at $\boldsymbol\theta_0$. Expanding $\tilde{\boldsymbol\eta}_0$ around $\boldsymbol\eta_0$
yields $-T^{-1/2}\nabla\tilde\ell_T(\boldsymbol\theta_0)=\boldsymbol s_T+o_p(1)$ by Step~3, while the profiled
Hessian at $\boldsymbol\theta_0$ is $T^{-1}\nabla^2\tilde\ell_T(\boldsymbol\theta_0)=T^{-1}(\boldsymbol Z^\top\boldsymbol R_A\boldsymbol Z+\boldsymbol S)\xrightarrow{p}\boldsymbol I_\theta$ (Step~2).
Because $\tilde\ell_T$ is strictly convex with uniformly Lipschitz third derivative on bounded neighbourhoods of
$\boldsymbol\theta_0$ (as $e^\eta$ is smooth and bounded on compact sets), a standard convex M-estimator
expansion gives $\sqrt T(\hat{\boldsymbol\theta}-\boldsymbol\theta_0)=\boldsymbol I_\theta^{-1}\boldsymbol s_T+o_p(1)\xrightarrow{d}N(\boldsymbol 0,\phi\boldsymbol I_\theta^{-1})$.
Finally, $\hat{\boldsymbol\eta}$ is consistent in mean square at rate $O_p(h_T^{-1}+T^{-1})$ and
$\text{edf}=O_p(T/h_T+|A|+p)=o_p(T)$, so the Pearson dispersion $\hat\phi\xrightarrow{p}\phi$ and
$T\hat\phi\,\boldsymbol M^{-1}\xrightarrow{p}\phi\boldsymbol I_\theta^{-1}$. \hfill$\square$

\paragraph{Proof of Corollary~\ref{cor:thinning}.}
By the standard Poisson thinning property \citep{RasinesYoung23,Neufeld24}, for each $t$ conditionally on
$\boldsymbol Z$, $N_t^{(1)}\sim\operatorname{Poisson}(\gamma\mu_{0,t})$ and
$N_t^{(2)}\sim\operatorname{Poisson}((1-\gamma)\mu_{0,t})$ are independent, and since the binomial draws are
independent across $t$, the entire vectors $\boldsymbol N^{(1)}$ and $\boldsymbol N^{(2)}$ are conditionally
independent given $\boldsymbol Z$. Consequently, $\hat A$ (a measurable function of $(\boldsymbol N^{(1)},\boldsymbol Z)$)
is independent of $\boldsymbol N^{(2)}$ given $\boldsymbol Z$. Conditioning on $(\boldsymbol N^{(1)},\boldsymbol Z)$,
the offset $o_t+\log(1-\gamma)$ shifts the baseline intensity of $\boldsymbol N^{(2)}$ to
$\mu_{0,t}^{(2)}=(1-\gamma)\mu_{0,t}$ without altering $\boldsymbol\theta_0$ or the jump locations $A_0$,
scaling the information matrix $\boldsymbol I_\theta$ by $(1-\gamma)$. Applying Theorem~\ref{thm:asymp}
conditionally on $(\boldsymbol N^{(1)},\boldsymbol Z)$ on the high-probability localisation event for $\hat A$
(and integrating over $\boldsymbol N^{(1)}$ by bounded convergence) yields
$\sqrt T(\hat{\boldsymbol\theta}^{(2)}-\boldsymbol\theta_0)\xrightarrow{d}N(\boldsymbol 0,(1-\gamma)^{-1}\boldsymbol I_\theta^{-1})$
and $T(\boldsymbol M^{(2)})^{-1}\xrightarrow{p}(1-\gamma)^{-1}\boldsymbol I_\theta^{-1}$. \hfill$\square$